\documentclass[a4paper,11pt]{article}
\pdfoutput=1

\usepackage{jheppub}

\usepackage[T1]{fontenc}
\usepackage{amsmath,amssymb}
\usepackage{booktabs}
\usepackage{microtype}
\usepackage{xspace}
\usepackage{xcolor}
\usepackage{tikz}
\usetikzlibrary{arrows.meta,calc,decorations.markings,decorations.pathmorphing}

\newcommand{\TeV}{\ensuremath{\,\text{TeV}}}
\newcommand{\GeV}{\ensuremath{\,\text{GeV}}}
\newcommand{\ab}{\ensuremath{\,\text{ab}}}
\newcommand{\fb}{\ensuremath{\,\text{fb}}}
\newcommand{\as}{\alpha_s}
\newcommand{\dd}{\mathrm{d}}
\newcommand{\pT}{p_T}

\newcommand{\mgamc}{\textsc{MadGraph5\_aMC@NLO}\xspace}
\newcommand{\ttW}{t\bar tW}
\newcommand{\ttWp}{t\bar tW^+}
\newcommand{\Gt}{\Gamma_t}
\newcommand{\LO}{\mathrm{LO}}

\newcommand{\dsP}{\dd\sigma_{\!P}}
\newcommand{\D}[2]{\mathcal{D}^{(#1)}_{#2}}
\newcommand{\mlb}{m(e^+,j_b)}

\title{\boldmath Multiplicative combination of NLO production and decay
  corrections in $t\bar tW$ production}

\author[a]{Rikkert Frederix}

\affiliation[a]{Department of Physics, Lund University, Box 118, 221 00 Lund, Sweden}

\emailAdd{rikkert.frederix@fysik.lu.se}

\abstract{
Predictions for $\ttW$ production in fiducial regions depend on the QCD
corrections to both the production and the decays of the top quarks. At
next-to-leading order (NLO) and in the narrow-width approximation, these
can be combined additively, as a strict expansion, or multiplicatively,
retaining the products of the production and decay corrections. We
compare the two for trilepton $\ttWp$ production at the $13\TeV$ LHC,
with spin correlations between production and decays in all terms. The
two combinations agree exactly for observables that are inclusive in
the decay products, but differ for those that depend on the $b$ jets:
the multiplicative rate is $4\%$ lower with two $b$ jets, and $8\%$ and
$17\%$ higher with one and none. These differences arise mainly because
the decay corrections, which move events to the categories with fewer
$b$ jets, also act on events with radiation in the production.
Keeping the top-quark width fixed under scale variations introduces a
spurious dependence on the decay scales, opposite to the dependence on
the production scales. With the conventional common variation of all
scales, the two partly cancel, and the uncertainty of the two-$b$-jet
rate is about $\pm8\%$ for both combinations, smaller than the
$\pm10$--$11\%$ of the production cross section alone. With widths that
follow the decay scales and independent variations of the production
and decay scales, it is $\pm11$--$12\%$. We conclude that the
conventional uncertainty estimates of NLO predictions with top-quark
decays are too small, and suggest the difference between the two
combinations as an additional uncertainty for observables that depend
on the $b$ jets. Beyond NLO, the multiplicative combination is an
alternative to the strict expansion for combining the corrections to
the production and to the decays.
}


\begin{document}
\maketitle
\flushbottom

\section{Introduction}
\label{sec:intro}

The production of a top-quark pair in association with a $W$ boson
($\ttW$) is one of the rarest Standard Model (SM) processes measured at
the LHC~\cite{CMS:2017ugv,ATLAS:2019fwo,CMS:2022tkv,ATLAS:2024moy,CMS:2025iwa}.
Its final states with two same-sign leptons or with three leptons and
$b$ jets make it an important background to the production of a Higgs
boson in association with a top-quark pair in multilepton final
states~\cite{ATLAS:2017ztq,CMS:2020mpn}, to the production of four top
quarks~\cite{ATLAS:2023ajo,CMS:2023ftu}, and to many searches for new
physics. Since, at the Born level, the $W$ boson is radiated off the
incoming quarks, the top quarks are produced with a sizeable
polarisation and a large leptonic charge
asymmetry~\cite{Maltoni:2014zpa}, which has been searched for and
measured in trilepton final states~\cite{ATLAS:2023xay,CMS:2025iwa}.
The measured $\ttW$ cross sections have consistently been larger than
the SM predictions. In the analyses of $t\bar tH$ and four-top-quark
production, the $\ttW$ background was found to require normalisation
factors between about 1.3 and
1.7~\cite{ATLAS:2019nvo,CMS:2019rvj,ATLAS:2020hpj,CMS:2020mpn}, and the
dedicated measurements at 13\TeV{} give
$868\pm40\,({\rm stat})\pm51\,({\rm syst})\fb$~\cite{CMS:2022tkv},
$880\pm80\fb$~\cite{ATLAS:2024moy} and
$938\pm45\,({\rm stat})\pm52\,({\rm syst})\fb$~\cite{CMS:2025iwa},
compared to the SM prediction of $766^{+52}_{-58}\fb$, obtained by
adding the electroweak corrections and the subleading contributions
through NLO of ref.~\cite{Buonocore:2023ljm} to the NNLO QCD prediction
with the leading-colour two-loop amplitudes of
ref.~\cite{Becchetti:2026awn}, with its scale and subleading-colour
uncertainties added in quadrature, i.e., a difference of about 1.2 to 2
standard deviations. The absolute differential cross sections measured in fiducial regions are larger
than the predictions in most regions of phase
space~\cite{ATLAS:2024moy,CMS:2025iwa}, while the normalised ones
generally agree well with them~\cite{ATLAS:2024moy}.

The NLO QCD corrections to the production of an on-shell $\ttW$ final
state have been known for more than a
decade~\cite{Badger:2010mg,Campbell:2012dh,Garzelli:2012bn,Maltoni:2014zpa,Maltoni:2015ena},
and the complete set of NLO electroweak and subleading contributions
has been computed as
well~\cite{Frixione:2015zaa,Dror:2015nkp,Frederix:2017wme,Frederix:2020jzp};
among these, the $tW\to tW$ scattering contributions of order
$\as\alpha^3$ are unexpectedly large~\cite{Dror:2015nkp,Frederix:2017wme}.
Soft-gluon resummation has been included at
NNLL~\cite{Broggio:2016zgg,Kulesza:2018tqz,Broggio:2019ewu}, and the
large corrections from the additional radiation have motivated
multi-jet merged
predictions~\cite{Frederix:2021agh}. More
recently, the NNLO QCD corrections to $\ttW$ production have been
computed, first with approximations for the two-loop
amplitudes~\cite{Buonocore:2023ljm}, and then with the two-loop
amplitudes in the leading-colour
approximation~\cite{Becchetti:2026awn,Becchetti:2025qlu,Becchetti:2025osw}.
With the latter, the NNLO corrections increase the inclusive cross
section by about $18\%$ with respect to NLO for a central scale
$m_t+m_W/2$~\cite{Buonocore:2023ljm,Becchetti:2026awn}, which places
the NNLO prediction above the upper edge of the NLO scale uncertainty,
${}^{+12.7\%}_{-11.5\%}$~\cite{Buonocore:2023ljm}.

The measurements are, however, performed in fiducial regions defined
by charged leptons and $b$ jets, so that the predictions require the
decays of the top quarks and the $W$ bosons. In the narrow-width
approximation (NWA), the spin correlations between production and
decays can be retained with LO
decays~\cite{Frixione:2007zp,Artoisenet:2012st}, and NLO QCD
corrections to the top-quark decays have been included in the NWA for
top-pair
production~\cite{Bernreuther:2004jv,Melnikov:2009dn,Bernreuther:2010ny,Campbell:2012uf}
and for $\ttW$~\cite{Bevilacqua:2020pzy,Bevilacqua:2020srb,Bevilacqua:2021tzp}.
The latter have been compared to full off-shell NLO QCD calculations
of the $\ell^\pm\ell^\pm\ell^\mp+b\bar b$ final
state~\cite{Bevilacqua:2020pzy,Denner:2020hgg,Bevilacqua:2020srb,Bevilacqua:2021tzp},
which also include the non-resonant and singly-resonant contributions,
the interferences and the non-factorisable corrections, and for which
also the NLO electroweak corrections are
known~\cite{Denner:2021hqi}. For the integrated fiducial cross section
with two $b$ jets in ref.~\cite{Bevilacqua:2020pzy} the full off-shell
effects are below $0.2\%$,
while they become large in the tails of some distributions, where the
singly-resonant contributions are
enhanced~\cite{Bevilacqua:2020pzy,Denner:2020hgg,Bevilacqua:2021tzp}.
The NLO QCD corrections to the decays, on the other hand, considerably
reduce the scale dependence of the fiducial cross section: with LO
decays it is about $10$--$11\%$, while with NLO decays, both in the NWA
and in the off-shell calculation, it is
${}^{+5\%}_{-7\%}$ or less~\cite{Bevilacqua:2020pzy}. In
ref.~\cite{Bevilacqua:2020pzy}, this reduction was attributed to a
compensation of the scale dependence of the production by the
corrections to the decays.

Two aspects of the combination of the NLO corrections to production and
decays are relevant in this context. The first is how the corrections
are combined. A strict NLO calculation requires that the
total top-quark width, which normalises the decays, is expanded in the
strong coupling as well~\cite{Melnikov:2009dn,Campbell:2012uf,Denner:2012yc}.
In off-shell calculations, on the other hand, the width enters the
propagators and cannot be expanded. The resulting difference is formally
of higher order, but amounts to a few per cent or more for top-pair
production~\cite{Denner:2012yc,Jezo:2023rht} and to $3$--$4\%$ for
the fiducial $\ttW$ cross section~\cite{Bevilacqua:2020pzy}. The
expansion is, however, not the only way to preserve the inclusive
normalisation: it is also preserved if the NLO width is kept unexpanded
and the products of the NLO corrections to production and decays are
retained, so that the NLO decays also act on the NLO corrections to the
production. The second aspect is
the scale at which the width is evaluated. In the NLO calculations of
$\ttW$ with top-quark decays, both off-shell and in the
NWA~\cite{Bevilacqua:2020pzy,Denner:2020hgg,Bevilacqua:2020srb,Denner:2021hqi,Bevilacqua:2021tzp},
the NLO width is computed at a renormalisation scale equal to the
top-quark mass and is kept fixed under scale variations, while the
decay matrix elements depend on the varied renormalisation scale. In
ref.~\cite{Bevilacqua:2020pzy}, it was estimated that this can
underestimate the scale dependence by up to $1.5\%$.
Related concerns have been raised for the normalisation of Higgs-boson
decays in associated production~\cite{Gauld:2019yng,Stremmer:2021bnk}.

In this paper, we study both aspects for trilepton $\ttWp$ production
at the LHC. We have implemented the additive and the multiplicative
combination of the NLO QCD corrections to production and to the two
top-quark decays in the NWA, with spin correlations, with independent
renormalisation scales for the production and for the top and antitop
decays, and with an NLO width that either follows the decay
renormalisation scale or is kept fixed. The implementation builds on
the fixed-order NLO mode of \mgamc~\cite{Alwall:2014hca,Argyropoulos:2026dte}.
We compare the difference between the two combinations, which are both
formally correct at NLO, to their scale uncertainties under different
conventions for the width and the scale variations. This allows us to
address the question whether the conventional uncertainty estimates of
NLO predictions for $\ttW$ with top-quark decays are too small, and to
discuss how, for the fiducial observables measured at the LHC, the
corrections to the production and to the decays can be combined beyond
NLO, and with the off-shell effects.

In the multiplicative combination as we use it, the NLO production
spin-density matrix is contracted with the NLO decays, each normalised
with its NLO width, and all products of the corrections are retained.
The products of relative order $\as^2$, with spin correlations, are
also part of the NNLO calculations of top-quark pair and single-top
production and
decay~\cite{Gao:2017goi,Behring:2019iiv,Czakon:2020qbd,Berger:2016oht,Campbell:2020fhf},
which therefore contain the terms by which the multiplicative and the
additive combinations differ at this order. There, they are combined
additively with the other NNLO terms, in a strict expansion in which
the width is expanded as well, and products of higher order, such as those of the
corrections to the production and to both decays, do not enter. The
multiplicative combination itself has been compared to the additive one
for the production and decay of squarks~\cite{Gavin:2014yga}, which are
scalars, so that there are no spin correlations between production and
decay, and it has been suggested for top quarks in
ref.~\cite{Jezo:2023rht}, as an alternative to the expansion of the
width. In the POWHEG BOX, the hardest emissions in the
production and in each of the decays can be generated
together~\cite{Campbell:2014kua,Jezo:2015aia,Jezo:2016ujg}, so that, as
in the multiplicative combination, the decay radiation also acts on
events with radiation in the production. The events are, however,
normalised to an NLO cross section at fixed underlying Born kinematics,
in which the production and decay corrections are added, so that their
products are included only through the generated emissions and not,
for example, for the virtual corrections.

This paper is organised as follows. In section~\ref{sec:combination},
we define the additive, multiplicative and unexpanded combinations of
the NLO corrections to production and decays, discuss their
higher-order content and the scale dependence of the top-quark width,
and describe the implementation. The setup is given in
section~\ref{sec:setup}. Results for the fiducial rates, their scale
dependence and differential distributions are presented in
section~\ref{sec:results}. In section~\ref{sec:discussion}, we discuss
the implications for fiducial $\ttW$ predictions: the scale
uncertainties of the NLO predictions with decays, their comparison with
the NNLO corrections to the production, and the combination of the
corrections to the production and to the decays beyond NLO and with the
off-shell effects. We conclude in
section~\ref{sec:conclusions}. The
reconstruction of the predictions that are derived from the integrations
and further checks of the implementation are described in
appendices~\ref{app:reconstruction} and~\ref{app:validation}.

\section{Combining NLO corrections to production and decays}
\label{sec:combination}

\subsection{Narrow-width approximation with spin correlations}
\label{sec:nwa}

We consider the process
\begin{equation}
  pp\to t\bar tW^+\to \big(b\,\ell_1^+\nu_1\big)\big(\bar b\,\ell_2^-\bar\nu_2\big)
  \big(\ell_3^+\nu_3\big)+X\,,
  \label{eq:process}
\end{equation}
in the NWA for the top quarks and the $W$ bosons. At LO, the
fully-differential cross section is
\begin{equation}
  \dd\sigma_{\LO}=\dsP^{(0)}\otimes\frac{\dd\Gamma_t^{(0)}}{\Gamma_t^{(0)}}
  \otimes\frac{\dd\Gamma_{\bar t}^{(0)}}{\Gamma_{\bar t}^{(0)}}\,,
  \label{eq:LO}
\end{equation}
where $\dsP^{(0)}$ is the Born cross section for $pp\to\ttWp$ and
$\dd\Gamma_t^{(0)}$ the differential LO width for $t\to bW^+$, both
with open top-quark spin indices and including the leptonic decay of
the corresponding $W$ boson at LO with spin correlations. With the
leptonic branching fractions of the $W$ bosons factored out and
$|V_{tb}|=1$, the integral of $\dd\Gamma_t^{(0)}$ is the total LO
top-quark width $\Gamma_t^{(0)}$ times the identity in spin space.
The symbol $\otimes$ denotes the contraction of the spin indices
of the top quarks and the combination of the production and decay
phase spaces. Integrating eq.~\eqref{eq:LO} over the decay products
thus gives the Born production cross section.

At NLO in QCD, both the production and the decays receive corrections,
\begin{equation}
  \dsP=\dsP^{(0)}+\dsP^{(1)}\,,\qquad
  \dd\Gamma_i=\dd\Gamma_i^{(0)}+\dd\Gamma_i^{(1)}\,,\qquad
  \Gamma_i^{(1)}=\int\dd\Gamma_i^{(1)}\,,\qquad
  g_i=\frac{\Gamma_i^{(1)}}{\Gamma_i^{(0)}}\,,
  \label{eq:corrections}
\end{equation}
with $i=t,\bar t$, where $\dsP^{(1)}$ and $\dd\Gamma_i^{(1)}$ contain
the virtual and real corrections and are fully differential, also in
the additional parton. For a massless $b$ quark and an on-shell $W$
boson, $g\equiv g_t=g_{\bar t}=-0.0858$ at a renormalisation scale
$m_t$, see section~\ref{sec:setup}. Corrections that connect the
production and the decays, or the two decays, as well as the
contributions without two resonant top quarks, are suppressed by
$\Gt/m_t$ for sufficiently inclusive
observables~\cite{Fadin:1993dz,Fadin:1993kt}, and are not included in
the NWA. It is useful to define the normalised LO decay densities and
the normalised NLO decay corrections,
\begin{equation}
  \D{0}{i}=\frac{\dd\Gamma_i^{(0)}}{\Gamma_i^{(0)}}\,,\qquad
  \D{1}{i}=\frac{\dd\Gamma_i^{(1)}-g_i\,\dd\Gamma_i^{(0)}}{\Gamma_i^{(0)}}\,,
  \qquad \int\D{0}{i}=1\,,\qquad\int\D{1}{i}=0\,.
  \label{eq:Bdef}
\end{equation}
The normalised decay corrections $\D{1}{i}$ only redistribute the
decay products over the phase space: integrated over all decay
products, they vanish. In a fiducial region, they do not, since the
real emission in the decays changes the momenta of the $b$ jets and
can add jets, which leads, for example, to migrations between the
regions with different numbers of $b$ jets.

\subsection{Additive, multiplicative and unexpanded combinations}
\label{sec:predictions}

The strict NLO prediction contains all contributions up to first order
in $\as$ relative to the LO, with the top-quark width in the
denominators expanded as well,
\begin{equation}
  \dd\sigma_\Sigma=\big(\dsP^{(0)}+\dsP^{(1)}\big)\otimes\D{0}{t}\otimes\D{0}{\bar t}
  +\dsP^{(0)}\otimes\Big(\D{1}{t}\otimes\D{0}{\bar t}
  +\D{0}{t}\otimes\D{1}{\bar t}\Big)
  \equiv\dd\sigma_P+\dd\delta_D\,.
  \label{eq:S}
\end{equation}
We call it the \emph{additive} combination ($\Sigma$, for sum). The
terms proportional to $g_i$ in $\D{1}{i}$ originate from the expansion
of the NLO width. The first term,
\begin{equation}
  \dd\sigma_P=\big(\dsP^{(0)}+\dsP^{(1)}\big)\otimes\D{0}{t}\otimes\D{0}{\bar t}\,,
  \label{eq:P}
\end{equation}
is the NLO prediction for the production with LO decays ($P$), which
uses the LO width, and $\dd\delta_D$ is the correction due to the NLO
decays, which integrates to zero.

In the \emph{multiplicative} combination ($\Pi$, for product), the production
cross section and both decay densities are evaluated at NLO and each
decay is normalised with the NLO width,
\begin{equation}
  \dd\sigma_\Pi=\big(\dsP^{(0)}+\dsP^{(1)}\big)
  \otimes\frac{\dd\Gamma_t^{(0)}+\dd\Gamma_t^{(1)}}{\Gamma_t^{(0)}+\Gamma_t^{(1)}}
  \otimes\frac{\dd\Gamma_{\bar t}^{(0)}+\dd\Gamma_{\bar t}^{(1)}}
  {\Gamma_{\bar t}^{(0)}+\Gamma_{\bar t}^{(1)}}\,.
  \label{eq:Pi}
\end{equation}
The two decay factors are the NLO approximations of the branching
densities of the top quarks, which are normalised to one, and the
product of the production cross section with these densities is the
natural form of the factorisation of production and decays in the NWA.

Both combinations are correct at NLO, and both preserve the inclusive
normalisation. Integrated over the decay products, $\sigma_\Sigma$ and
$\sigma_\Pi$ are equal to the NLO production cross section, provided
that the production scales are independent of the decay kinematics
and each decay width is evaluated at the same scale as the
corresponding differential width. This holds not only for
the total cross section, but for every observable that is fully
inclusive in the decay products, i.e., that depends only on the momenta
of the top quarks, of the associated $W$ boson and of the partons from
the production. For such observables, the additive and multiplicative
combinations are exactly identical, bin by bin, and equal to the NLO
production cross section, $\dd\sigma_\Sigma=\dd\sigma_\Pi=\dsP^{(0)}+\dsP^{(1)}$.
The additive and multiplicative combinations can therefore differ only
for observables that depend on the decay products, through the
distributions or through the cuts on the leptons and jets.

To make their difference explicit, we write each decay factor of the
multiplicative combination as
\begin{equation}
  \frac{\dd\Gamma_i^{(0)}+\dd\Gamma_i^{(1)}}{\Gamma_i^{(0)}+\Gamma_i^{(1)}}
  =\D{0}{i}+\frac{\D{1}{i}}{1+g_i}\,,
\end{equation}
so that, for $g_t=g_{\bar t}=g$,
\begin{align}
  \dd\sigma_\Pi-\dd\sigma_\Sigma&=\dd\Delta_{PD}+\dd\Delta_\Gamma+\dd\Delta_{DD}\,,
  \label{eq:PimS}\\
  \dd\Delta_{PD}&=\frac{1}{1+g}\,\dsP^{(1)}\otimes
  \Big(\D{1}{t}\otimes\D{0}{\bar t}+\D{0}{t}\otimes\D{1}{\bar t}\Big)\,,\nonumber\\
  \dd\Delta_\Gamma&=-\frac{g}{1+g}\,\dd\delta_D\,,\nonumber\\
  \dd\Delta_{DD}&=\frac{1}{(1+g)^2}\,\big(\dsP^{(0)}+\dsP^{(1)}\big)
  \otimes\D{1}{t}\otimes\D{1}{\bar t}\,.\nonumber
\end{align}
The term $\Delta_{PD}$ applies the NLO decay corrections to the NLO
correction to the production, $\Delta_\Gamma$ accounts for the
normalisation of the decay corrections with the NLO rather than the LO
width, and $\Delta_{DD}$ contains the products of the corrections to the
two decays. Each of them vanishes when integrated over the decay
products. They start at relative order $\as^2$ and, through the factors
$1/(1+g)$ and the product of the corrections to the production and to
both decays in $\Delta_{DD}$, also contain terms of relative order
$\as^3$ and higher. Their leading terms are part of the NNLO
corrections in the NWA, but the remaining NNLO corrections, to the
production and to the decays, are included in neither combination.

A third combination is the one to which a full off-shell calculation
reduces. There, the squared top-quark propagators,
$1/[(p^2-m_t^2)^2+m_t^2\Gt^2]$, contain the total width, and the NLO
calculation is performed with the NLO width,
$\Gt=\Gamma_t^{(0)}+\Gamma_t^{(1)}$. In the narrow-width limit, each of
them gives a factor $\pi\,\delta(p^2-m_t^2)/(m_t\Gt)$, while the
numerator is expanded strictly at NLO in the fixed-order calculation of
the full process. The off-shell calculation therefore reduces to the
\emph{unexpanded} combination ($U$),
\begin{equation}
  \dd\sigma_U=\frac{\big(\dsP^{(0)}+\dsP^{(1)}\big)\otimes
  \dd\Gamma_t^{(0)}\otimes\dd\Gamma_{\bar t}^{(0)}
  +\dsP^{(0)}\otimes\Big(\dd\Gamma_t^{(1)}\otimes\dd\Gamma_{\bar t}^{(0)}
  +\dd\Gamma_t^{(0)}\otimes\dd\Gamma_{\bar t}^{(1)}\Big)}
  {\big(\Gamma_t^{(0)}+\Gamma_t^{(1)}\big)\big(\Gamma_{\bar t}^{(0)}+\Gamma_{\bar t}^{(1)}\big)}\,,
  \label{eq:N}
\end{equation}
which is also the NWA used in the comparisons with the off-shell
calculations in refs.~\cite{Bevilacqua:2020pzy,Bevilacqua:2021tzp}.
Its numerator is the same as the one of the additive combination, but
its denominator is not expanded. It follows that, for $g_t=g_{\bar t}=g$,
and for every observable,
\begin{equation}
  \frac{\dd\sigma_U}{\dd\sigma_\Sigma}=\frac{1}{(1+g)^2}
  \left(1+\frac{2g}{K}\right),\qquad
  K=\frac{\dd\sigma_\Sigma}{\dd\sigma_{\LO}}\,,
  \label{eq:NoverS}
\end{equation}
where $K$ is the local NLO $K$ factor, with LO and NLO evaluated with
the same parton densities. Equivalently,
$\dd\sigma_U\simeq0.991\,\dd\sigma_{\LO}+1.197\,(\dd\sigma_\Sigma-\dd\sigma_{\LO})$:
compared to the additive combination, the unexpanded one leaves the LO
contribution almost unchanged, but enhances the NLO correction by about
$20\%$, since the NLO correction to the width is negative, $g<0$. The
unexpanded prediction is therefore larger than the additive one for
$K>2/(2+g)\simeq1.045$, and the ratio approaches
$1/(1+g)^2\simeq1.20$ where the LO vanishes, for example above the
endpoint of $\mlb$. In the
unexpanded combination, the NLO production correction is accompanied by
LO decays only, but it is normalised with the NLO widths. Integrated over
the decay products, it therefore does not reproduce the NLO production
cross section,
\begin{equation}
  \int_{\rm decays}\dd\sigma_U=\frac{(1+2g)\,\dsP^{(0)}+\dsP^{(1)}}{(1+g)^2}
  \simeq 0.991\,\dsP^{(0)}+1.197\,\dsP^{(1)}\,.
  \label{eq:Nincl}
\end{equation}
The violation of the inclusive normalisation is of relative order
$\as^2$, and it is the origin of the spurious terms discussed in
ref.~\cite{Jezo:2023rht}. For $\ttW$, with its large production $K$
factor, it is not small: without cuts, $\sigma_P/\sigma_{\LO}\simeq1.54$,
see appendix~\ref{app:validation}, and eq.~\eqref{eq:Nincl} exceeds the
NLO production cross section by $6.3\%$. In the multiplicative
combination, on the other hand, the NLO production correction is
accompanied by the NLO decay corrections, which compensate its
normalisation with the NLO width.

\subsection{Scale dependence and the top-quark width}
\label{sec:scales}

In the NWA, the production and the decays factorise, and each of them
can be evaluated at its own scales: the production at the
renormalisation and factorisation scales $\mu_R$ and $\mu_F$, and each
decay at its own renormalisation scale, $\mu_t$ or $\mu_{\bar t}$. The
natural scale of a top-quark decay is the top-quark mass: in the rest
frame of the top quark, all energies and virtualities in the decay are
of the order of $m_t$ or smaller, independently of the production
kinematics. A production scale, such as the dynamic scale used below,
instead grows with the boost of the top quarks. Using it for the decays
would make the decay corrections depend on the production kinematics,
and would evaluate them at a different scale than the total width that
normalises them. We therefore set the central decay scales to $m_t$ and
vary them independently of the production scales, as in the NNLO
calculation of $t$-channel single-top production and decay in
ref.~\cite{Berger:2016oht}. In an off-shell calculation of the full
process, this separation is not available, and a single renormalisation
scale is used for the production and the decays.

Since the Born decay $t\to b\ell^+\nu$ does not depend on $\as$ and
the top-quark mass is renormalised on shell, the only dependence of the
NLO decay correction on $\mu_i$ is through the coupling,
\begin{equation}
  \dd\Gamma_i^{(1)}(\mu_i)=r(\mu_i)\,\dd\Gamma_i^{(1)}(m_t)\,,\qquad
  r(\mu)=\frac{\as(\mu)}{\as(m_t)}\,,
  \label{eq:decayscale}
\end{equation}
locally in the phase space. Consistency between the decay densities and
the width that normalises them then requires that the NLO width is
evaluated at the same scale,
\begin{equation}
  \Gamma_i^{(1)}(\mu_i)=r(\mu_i)\,\Gamma_i^{(1)}(m_t)\,,
  \label{eq:runningwidth}
\end{equation}
in which case $\int\D{1}{i}=0$ at every scale, and the integrals of
$\dd\sigma_\Sigma$ and $\dd\sigma_\Pi$ over the decay products do not depend
on $\mu_t$ and $\mu_{\bar t}$ at all. We refer to this as the
\emph{scale-dependent width}. A residual dependence on the decay scales of a
fiducial cross section then only reflects the migrations induced by the
decay corrections, $\delta_D\propto r(\mu_i)$, which are a physical
effect. With a \emph{fixed width}, $\Gamma_i^{(1)}=\Gamma_i^{(1)}(m_t)$
for all $\mu_i$, as is used in the NLO calculations of $\ttW$ with
top-quark
decays~\cite{Bevilacqua:2020pzy,Denner:2020hgg,Bevilacqua:2020srb,Denner:2021hqi,Bevilacqua:2021tzp},
the normalised decay correction acquires a term
$(r(\mu_i)-1)\,g\,\D{0}{i}$ that does not integrate to zero, and, with
$\dd\sigma_\Sigma$ and $\dd\sigma_\Pi$ denoting the predictions with the
scale-dependent width,
\begin{align}
  \dd\sigma_\Sigma^{\rm fixed}&=\dd\sigma_\Sigma
  +g\,\big[r(\mu_t)+r(\mu_{\bar t})-2\big]\,\dd\sigma_{\LO}\,,
  \label{eq:Sfixed}\\
  \dd\sigma_\Pi^{\rm fixed}&=\dd\sigma_\Pi\,
  \frac{\big[1+g\,r(\mu_t)\big]\big[1+g\,r(\mu_{\bar t})\big]}{(1+g)^2}\,,
  \label{eq:Pifixed}
\end{align}
and similarly for the unexpanded combination. These spurious terms
change all observables, including the inclusive cross section. For
$\mu_t=\mu_{\bar t}=m_t/2$ ($2m_t$), they change the multiplicative
prediction by $-2.0\%$ ($+1.6\%$), and the additive one by $-1.8\%$
($+1.5\%$) times $\sigma_{\LO}/\sigma_\Sigma$. Since a lower scale increases
the production cross section, but also the magnitude of the negative NLO
corrections in the decay numerators, while the widths in the
denominators are fixed, these terms are anti-correlated with the
dependence on the production scale. When the production and decay
scales are varied together, as is necessarily done in an off-shell
calculation with a single renormalisation scale, they partially
compensate it.

We vary the four scales independently by factors of two around their
central values, $\mu_R=\xi_R\mu_0$, $\mu_F=\xi_F\mu_0$,
$\mu_t=\xi_t m_t$ and $\mu_{\bar t}=\xi_{\bar t}m_t$, with
$\xi\in\{1/2,1,2\}$, which gives 81 scale combinations. From these, we
consider the following envelopes:
\begin{itemize}
\item P7: the seven-point variation of the production scales,
  $1/2\leq\xi_R/\xi_F\leq2$, with the decay scales at their central
  values;
\item C7: the seven-point variation of the production scales with the
  decay scales correlated to the production renormalisation scale,
  $\xi_t=\xi_{\bar t}=\xi_R$, which mimics the conventional variation of
  a single renormalisation scale in an off-shell calculation;
\item I63: the seven production points combined with independent
  variations of the two decay scales, $7\times3\times3$
  points.\footnote{For the fiducial rates of section~\ref{sec:rates}, the I63
    envelope does not change if the two decay scales are kept equal,
    $\xi_t=\xi_{\bar t}$ ($7\times3$ points), or if the two production
    points with $\xi_R/\xi_F=4$ and $1/4$ are included (all 81
    points).}
\end{itemize}
The C7
variation reproduces the correlation of the scales in an off-shell
calculation, but not its central value: there, also the coupling in the
decay matrix elements is evaluated at the production scale, whereas our
central decay scales are $m_t$. We quantify this difference in
section~\ref{sec:underestimated}.

\subsection{Implementation}
\label{sec:implementation}

The calculation is performed with an extension of the fixed-order NLO
mode of \mgamc~\cite{Alwall:2014hca,Argyropoulos:2026dte} to
production-and-decay chains in
the NWA, in which the production and each of the decays can be
computed at LO or at NLO in QCD. The infrared singularities are
subtracted with the FKS
method~\cite{Frixione:1995ms,Frixione:1997np,Frederix:2009yq},
separately in the production and in each decay, where the FKS mappings
in the decays preserve the momentum of the decaying top quark. The
one-loop amplitudes of the production are computed with
MadLoop~\cite{Hirschi:2011pa,Alwall:2014hca}, using
Ninja~\cite{Mastrolia:2012bu,Peraro:2014cba} and
COLLIER~\cite{Denner:2016kdg} for the reduction, and those of the
top-quark decays analytically, with the form factors of
ref.~\cite{Campbell:2004ch} for a massless $b$ quark, which we have
checked against MadLoop, see appendix~\ref{app:validation}. The spin correlations
are retained for all contributions by computing the production and
decay amplitudes with open helicity indices of the top quarks and
contracting the corresponding spin-density matrices, also for the
virtual, real and subtraction contributions. The leptonic $W$-boson
decays are included in the same way at LO. In the additive combination,
each contribution in eq.~\eqref{eq:S} corresponds to a separate set of
events and counter-events, and the width counterterm,
$-g_i\,\dsP^{(0)}\otimes\D{0}{t}\otimes\D{0}{\bar t}$, is added to the
Born contribution. In both combinations, all events are evaluated with
the scale dependence of eqs.~\eqref{eq:decayscale}
and~\eqref{eq:runningwidth}, or with fixed widths, and the 81 scale
combinations are obtained by reweighting~\cite{Frederix:2011ss}.

The spin-density-matrix implementation of the additive combination has
been checked in full against an independent implementation. In the
latter, the complete set of Feynman diagrams of the full process,
including the decays, is generated, the diagrams are filtered to those
that contain the $s$-channel top- and antitop-quark propagators, the
denominators of these propagators are removed, and the factors of the
top-quark width of the NWA are included. The two implementations agree
point by point in phase space.

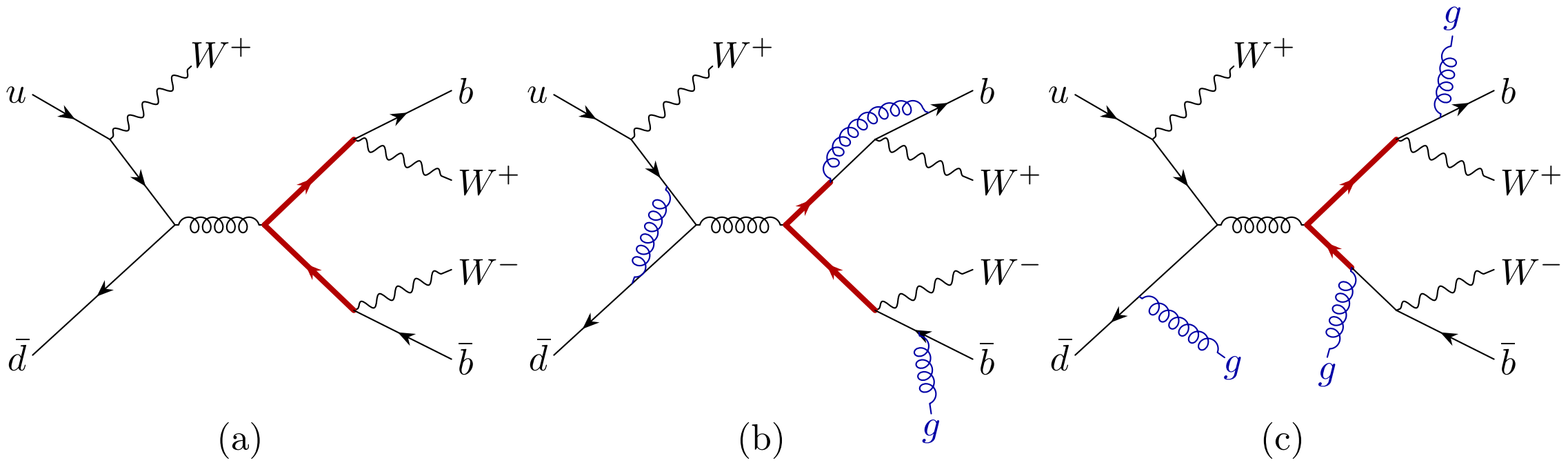
\begin{figure}[t]
  \centering
\begin{tikzpicture}[
    x=0.78cm, y=0.78cm, line cap=round, line join=round,
    every node/.style={font=\small},
    lbl/.style={inner sep=1.5pt},
    fermion/.style={draw, postaction={decorate}, decoration={markings,
      mark=at position #1 with {\arrow{Stealth[length=4.6pt, width=3.6pt]}}}},
    fermion/.default=0.55,
    top/.style={fermion=#1, line width=1.5pt, draw=topred, color=topred},
    top/.default=0.55,
    gluon/.style={draw, decorate, decoration={coil, amplitude=2.1pt, segment length=3.3pt,
      aspect=0.9, pre length=1pt, post length=1pt}},
    boson/.style={draw, decorate, decoration={snake, amplitude=1.5pt, segment length=5.4pt,
      pre length=1pt, post length=1pt}},
    corr/.style={draw=corrblue, color=corrblue},
    vtx/.style={circle, fill, inner sep=0pt, minimum size=1.8pt},
  ]
  \colorlet{topred}{red!70!black}
  \colorlet{corrblue}{blue!65!black}
  \newcommand{\skeleton}[3]{%
    \coordinate (u) at (0, 1.6);
    \coordinate (d) at (0, -1.6);
    \coordinate (w) at (0.95, 1.05);
    \coordinate (q) at (1.75, 0);
    \coordinate (g) at (2.85, 0);
    \coordinate (t) at (3.95, 1.05);
    \coordinate (tb) at (3.95, -1.05);
    \draw[fermion] (u) node[lbl, left] {$u$} -- (w);
    \draw[boson] (w) -- (1.95, 1.95) node[lbl, above right=-2pt] {$W^+$};
    \draw[gluon] (q) -- (g);
    \draw[boson] (t) -- (5.15, 0.55) node[lbl, right] {$W^+$};
    \draw[boson] (tb) -- (5.15, -0.55) node[lbl, right] {$W^-$};
  }
  %
  \begin{scope}
    \skeleton{}{}{}
    \draw[fermion] (w) -- (q);
    \draw[fermion] (q) -- (d) node[lbl, left] {$\bar d$};
    \draw[top] (g) -- (t);
    \draw[top] (tb) -- (g);
    \draw[fermion] (t) -- (5.15, 1.65) node[lbl, right] {$b$};
    \draw[fermion] (5.15, -1.65) node[lbl, right] {$\bar b$} -- (tb);
    \node at (2.55, -2.65) {(a)};
  \end{scope}
  %
  \begin{scope}[xshift=5.0cm]
    \skeleton{}{}{}
    \coordinate (l1) at ($(w)!0.55!(q)$);
    \coordinate (l2) at ($(q)!0.45!(d)$);
    \draw[fermion=0.45] (w) -- (q);
    \draw[fermion=0.8] (q) -- (d) node[lbl, left] {$\bar d$};
    \draw[gluon, corr] (l1) -- (l2);
    \coordinate (pt) at ($(g)!0.5!(t)$);
    \coordinate (pb) at ($(t)!0.55!(5.15, 1.65)$);
    \draw[top=0.6] (g) -- (pt);
    \draw (pt) -- (t);
    \draw[fermion=0.75] (t) -- (5.15, 1.65) node[lbl, right] {$b$};
    \draw[gluon, corr] (pt) to[bend left=55] (pb);
    \coordinate (pbb) at ($(tb)!0.45!(5.15, -1.65)$);
    \draw[top] (tb) -- (g);
    \draw[fermion=0.6] (5.15, -1.65) node[lbl, right] {$\bar b$} -- (tb);
    \draw[gluon, corr] (pbb) -- ($(pbb)+(0.15, -1.0)$) node[lbl, below] {$g$};
    \node at (2.55, -2.65) {(b)};
  \end{scope}
  %
  \begin{scope}[xshift=10.0cm]
    \skeleton{}{}{}
    \coordinate (pd) at ($(q)!0.55!(d)$);
    \draw[fermion] (w) -- (q);
    \draw[fermion=0.75] (q) -- (d) node[lbl, left] {$\bar d$};
    \draw[gluon, corr] (pd) -- ($(pd)+(1.05, -0.75)$) node[lbl, below right=-2pt] {$g$};
    \coordinate (pb) at ($(t)!0.45!(5.15, 1.65)$);
    \draw[top] (g) -- (t);
    \draw[fermion=0.75] (t) -- (5.15, 1.65) node[lbl, right] {$b$};
    \draw[gluon, corr] (pb) -- ($(pb)+(0.15, 1.0)$) node[lbl, above] {$g$};
    \coordinate (ptb) at ($(g)!0.5!(tb)$);
    \draw[top=0.6] (ptb) -- (g);
    \draw (tb) -- (ptb);
    \draw[fermion] (5.15, -1.65) node[lbl, right] {$\bar b$} -- (tb);
    \draw[gluon, corr] (ptb) -- ($(ptb)+(-0.3, -1.1)$) node[lbl, below] {$g$};
    \node at (2.55, -2.65) {(c)};
  \end{scope}
\end{tikzpicture}
  \caption{Representative amplitudes of the full process in the NWA:
    (a) at the Born level; (b) with one-loop corrections to the
    production and to the top-quark decay, and a real emission off the
    $\bar b$ quark in the antitop-quark decay; (c) with real emissions in
    the production, off the $b$ quark in the top-quark decay, and off the
    antitop quark in its decay. The thick red lines are the on-shell top
    and antitop quarks that connect the production and the decays, and
    the QCD corrections are shown in blue; the leptonic decays of the $W$
    bosons are not shown. In the multiplicative combination, amplitudes
    such as (b), interfered with the tree-level amplitudes of the same
    final state, and the squares of amplitudes such as (c) contribute,
    with full spin correlations between the production and both
    decays.}
  \label{fig:diagrams}
\end{figure}

The multiplicative combination with spin correlations is considerably
more involved. In this combination, the cross section at a phase-space
point is the contraction of three spin-density matrices at NLO: the one
of the production, with the spin indices of the top and of the antitop
quark open, and the ones of the two decays. Each of them consists of a
Born-like part, which collects the Born, virtual and integrated
subtraction terms together with the subtraction counter-events, and a
real-emission part, with its own kinematics. Their product contains, in
addition to the strict NLO terms, all products of the corrections. In
terms of amplitudes of the full process, these are contributions beyond
NLO: for example, the product of the virtual corrections to the
production and to the top-quark decay with the real emission in the
antitop-quark decay contains the interference of two-loop amplitudes such
as the one in figure~\ref{fig:diagrams}(b) with tree-level ones, and the
product of the three real emissions gives the squares of tree-level
amplitudes with three additional partons, such as the one in
figure~\ref{fig:diagrams}(c).
With spin correlations, none of these terms factorises into a product of
spin-summed corrections. The virtual corrections enter as density
matrices that are not diagonal in the helicities of the top quarks;
the decay density matrices, including their virtual and real
corrections, have to be evaluated in the rest frames of the top quarks
of the respective production kinematics, which differ between the
Born-like and the real-emission parts of the production; and the
helicity bases of the production and the decays have to match in each
term. Moreover, the infrared singularities have to cancel within each
of the three factors separately. For every phase-space point, the
Born-like and real-emission parts of the three factors are therefore
combined into $2^3$ products, which are contracted and passed to the
analysis as separate events and counter-events, with up to three
additional partons, one from the production and one from each decay.
For the production and decay of scalar particles, such as
squarks~\cite{Gavin:2014yga}, all this is considerably simpler: the density matrices reduce to numbers,
the decays are isotropic in the rest frame of the decaying particle,
and the multiplicative combination amounts to a product of independent
production and decay factors.

Since the additive and multiplicative combinations are computed with
different parts of the implementation, their identity for observables
that are inclusive in the decay products provides a strong check. In
separate integrations without any cuts, the total rates of the two
combinations agree, $\sigma_\Pi/\sigma_\Sigma-1=(-0.13\pm0.15)\%$, and so do
sixteen distributions of the top quarks, of the associated $W$ boson and
of the systems that they form, which are completely inclusive in the
decay products, within the statistical uncertainties. These and further
checks of the implementation are collected in
appendix~\ref{app:validation}.

We have also compared our implementation of the NWA with the one of
ref.~\cite{Bevilacqua:2020pzy}, in a setup matched to that reference,
with its parameters, parton densities, fiducial cuts and the fixed scale
$\mu_0=m_t+m_W/2$ for production and decays. Our unexpanded prediction
for $\ttWp$ ($t\bar tW^-$) is $122.9\pm2.9\ab$ ($67.9\pm0.7\ab$), with a
seven-point envelope of $[114.2,129.4]\ab$ for $\ttWp$, compared to
$123.0\ab$ ($68.0\ab$) and $[114.3,129.3]\ab$ in that reference, and our
prediction with LO decays is $126.5\pm0.4\ab$ ($70.8\pm1.0\ab$),
compared to $127.0\ab$ ($69.8\ab$).

\section{Setup}
\label{sec:setup}

We consider the process in eq.~\eqref{eq:process} at
$\sqrt{s}=13\TeV$, for one assignment of lepton flavours: the
top-quark decay gives a positron, the antitop-quark decay an electron and
the associated $W^+$ boson an antimuon, i.e., the final state is
$e^+e^-\mu^++b\bar b+3\nu$. This avoids the combinatorics of identical
leptons from different parents in the analysis. Production is computed
in the five-flavour scheme, with massless $b$ quarks and all
contributions of order $\as^2\alpha^6$ at LO, i.e., the subleading
electroweak production channels are not included. We use
$m_t=172.5\GeV$, $m_W=80.385\GeV$, $m_Z=91.1876\GeV$, a diagonal CKM
matrix, and the $G_\mu$ scheme with
$G_F=1.1663787\cdot10^{-5}\GeV^{-2}$, i.e.,
$\alpha^{-1}=132.233$. The parton densities and $\as$ are those of
NNPDF4.0 at NLO with $\as(m_Z)=0.118$~\cite{NNPDF:2021njg}, accessed
through LHAPDF~\cite{Buckley:2014ana}; the same set and coupling are used
for all predictions, including the LO, and in the decays. All $W$
bosons are on shell, and their leptonic decays are normalised with the
fixed width $\Gamma_W=2.0977\GeV$. The top-quark widths for an on-shell
$W$ boson and a massless $b$ quark at $\mu_t=m_t$
are~\cite{Jezabek:1988iv,Czarnecki:1990kv,Li:1990qf,Campbell:2012uf}
\begin{equation}
  \Gamma_t^{(0)}=1.48063\GeV\,,\qquad
  \Gamma_t^{(0)}+\Gamma_t^{(1)}(m_t)=1.35355\GeV\,,
  \qquad g=-0.08583\,,
  \label{eq:widths}
\end{equation}
where $\as(m_t)=0.10767$ is taken from the parton densities. With the
scale-dependent width of eq.~\eqref{eq:runningwidth}, $r(m_t/2)=1.1052$ and
$r(2m_t)=0.9133$, the NLO width is $1.3402\GeV$ and $1.3646\GeV$ at
$\mu_t=m_t/2$ and $2m_t$, respectively.

The central production scales are
\begin{equation}
  \mu_0=\frac12\Big[m_T(t)+m_T(\bar t)+m_T(W^+)\Big]\,,
  \label{eq:scale}
\end{equation}
where $m_T=\sqrt{m^2+\pT^2}$ are the transverse masses of the
(undecayed) top quarks and of the associated $W$ boson, so that
$\mu_0\geq m_t+m_W/2$. The central decay scales are
$\mu_t=\mu_{\bar t}=m_t$.

We require three charged leptons with $\pT(\ell)\geq20\GeV$ and
$|\eta(\ell)|<2.5$, and an invariant mass of the opposite-sign electron
pair $m(e^+e^-)>12\GeV$. The QCD partons are clustered into jets with
the anti-$k_T$ algorithm~\cite{Cacciari:2008gp} with $R=0.4$, as
implemented in FastJet~\cite{Cacciari:2011ma}, and jets are accepted
for $\pT(j)\geq25\GeV$ and $|\eta(j)|<2.5$. Each lepton must be
separated from all accepted jets by
$\Delta R(\ell,j)\geq\min(0.4,\,0.04+10\GeV/\pT(\ell))$. There is no
requirement on the missing transverse momentum, and no veto on
$Z$-boson masses. At this stage jets enter only through the lepton
isolation. We refer to this selection, with no requirement on the
number of $b$ jets, as the lepton-only selection, $N_b\geq0$.
An accepted jet is a $b$ ($\bar b$) jet if it contains the
$b$ ($\bar b$) quark, but not the $\bar b$ ($b$) quark; a jet containing
both is an ordinary jet. The lepton-only selection is divided into the
exclusive categories with $N_b=0$, $1$ and $2$ $b$ jets. The $N_b=2$
category is the closest to the signal regions of the measurements, in
which one or more $b$-tagged jets are
required~\cite{ATLAS:2024moy,CMS:2025iwa}; the categories with fewer $b$
jets are populated mainly by events in which a $b$ jet fails the
acceptance or merges with another jet, and are sensitive to the
modelling of the radiation in the decays. Our selection is a
theoretical one: we do not include parton showers and hadronisation,
the partonic
isolation criterion replaces the experimental overlap removal, and the
$b$ tagging is ideal.

For each of the four predictions, the additive and multiplicative
combinations with scale-dependent and with fixed widths, we perform ten
independent integrations, each with a requested relative accuracy of
$0.2\%$ and with different random-number seeds, and average them with
equal weights. Each integration gives the predictions at all 81 scale
combinations of section~\ref{sec:scales} at once, through the stored
scale weights of every event~\cite{Frederix:2011ss}. The predictions
with fixed and scale-dependent widths use the
same seeds and the same integrand at the central scales; they differ in
their scale weights at non-central decay scales. Statistical
uncertainties of ratios and other non-linear combinations are obtained
from the scatter of the ten integrations, taking into account the
correlations between predictions with the same seeds. The relative statistical
uncertainty of the lepton-only rate is $0.05\%$, and that of the
$N_b=2$ rate $0.06\%$ ($0.07\%$) for the additive (multiplicative)
combination. For $N_b=0$ it is $0.3\%$ ($0.7\%$). These uncertainties
are consistent with the ones estimated by the integrator for each run.

From these four predictions, we reconstruct the LO prediction,
$\dd\sigma_{\LO}$, the prediction with LO decays, $\dd\sigma_P$, the
decay correction, $\dd\delta_D$, the unexpanded prediction,
$\dd\sigma_U$, and the terms of eq.~\eqref{eq:PimS}; the procedure,
which is exact and requires no additional integrations, is described in
appendix~\ref{app:reconstruction}. In our LO prediction, the NLO parton
densities and coupling are used.

\section{Results}
\label{sec:results}

\subsection{Fiducial rates}
\label{sec:rates}

\begin{table}[t]
  \centering
  \begin{tabular}{@{}lrrrr@{}}
\toprule
$\sigma$ [ab] & $N_b\geq0$ & $N_b=2$ & $N_b=1$ & $N_b=0$\\
\midrule
$\sigma_{\rm LO}$ & $161.40\,(6)$ & $121.10\,(4)$ & $35.11\,(3)$ & $5.18\,(1)$\\
$\sigma_{P}$ & $237.99\,(12)$ & $179.07\,(10)$ & $51.09\,(8)$ & $7.82\,(3)$\\
$\sigma_{\Sigma}$ & $237.18\,(13)$ & $166.63\,(10)$ & $60.96\,(8)$ & $9.58\,(3)$\\
$\sigma_{\Pi}$ & $236.89\,(12)$ & $159.95\,(11)$ & $65.74\,(7)$ & $11.20\,(8)$\\
$\sigma_{U}$ & $250.66\,(15)$ & $174.51\,(12)$ & $65.74\,(9)$ & $10.40\,(4)$\\
\midrule
$\delta_P$ & $76.59\,(9)$ & $57.97\,(9)$ & $15.98\,(7)$ & $2.64\,(3)$\\
$\delta_D$ & $-0.81\,(1)$ & $-12.44\,(2)$ & $9.87\,(2)$ & $1.76\,(1)$\\
\midrule
$\sigma_P/\sigma_{\rm LO}$ & $1.475\,(1)$ & $1.479\,(1)$ & $1.455\,(2)$ & $1.509\,(5)$\\
$\sigma_\Pi/\sigma_\Sigma$ & $0.999\,(1)$ & $0.960\,(1)$ & $1.078\,(2)$ & $1.168\,(10)$\\
$\sigma_U/\sigma_\Sigma$ & $1.057$ & $1.047$ & $1.078$ & $1.085$\\
\bottomrule
\end{tabular}

  \caption{Fiducial rates, in ab, in the lepton-only selection,
    $N_b\geq0$, and in the exclusive categories with $N_b=2$, $1$ and $0$
    $b$ jets, at the central scales. LO: Born production and decays; $P$: NLO
    production and LO decays, eq.~\eqref{eq:P}; $\Sigma$: additive,
    eq.~\eqref{eq:S}; $\Pi$: multiplicative, eq.~\eqref{eq:Pi}; $U$:
    unexpanded, eq.~\eqref{eq:N}. $\delta_P=\sigma_P-\sigma_{\LO}$ and
    $\delta_D=\sigma_\Sigma-\sigma_P$ are the NLO corrections to the
    production and to the decays in the additive combination. The
    numbers in parentheses are the statistical uncertainties on the
    last digit(s); uncertainties below half a unit in the last digit are
    not shown.}
  \label{tab:rates}
\end{table}

The fiducial rates at the central scales are given in
table~\ref{tab:rates}. The NLO corrections to the production are large,
$\sigma_P/\sigma_{\LO}\simeq1.47$, and almost independent of the number
of $b$ jets. The decay corrections, $\delta_D$, do not change the
inclusive cross section and have a small effect on the lepton-only
selection, $-0.5\%$ of the LO rate. They do, however, redistribute the
events between the $b$-jet categories: they reduce the rate with two
$b$ jets by $10\%$ of the LO rate, and increase the rates with one and
with zero $b$ jets by $28\%$ and $34\%$. This is mostly due to gluons
radiated off the $b$ quarks outside of the $b$ jet, which reduce the
transverse momentum of the $b$ jet below the acceptance threshold. To a
lesser extent, the radiation is clustered with the $b$ quark of the
other top quark, or causes a lepton to fail the isolation.

For the lepton-only selection, the additive and multiplicative
predictions agree, $\sigma_\Pi/\sigma_\Sigma=0.9988\pm0.0008$, as expected
from the small decay correction. In the $b$-jet categories, the
multiplicative combination amplifies the migrations: it is $4.0\%$
lower than the additive one for $N_b=2$, and $7.8\%$ and $16.8\%$
higher for $N_b=1$ and $0$. The unexpanded prediction is higher than
the additive one in all selections: by $5.7\%$ for the lepton-only
selection and by $4.7\%$, $7.8\%$ and $8.5\%$ for $N_b=2$, $1$ and $0$,
increasing with the local $K$ factors,
$\sigma_\Sigma/\sigma_{\LO}=1.38$, $1.74$ and $1.85$, as in
eq.~\eqref{eq:NoverS}.

For the rate with two $b$ jets, the three NLO predictions thus differ by
up to $9.1\%$, $\sigma_U/\sigma_\Pi=1.091\pm0.001$. Their order follows
from the treatment of the NLO correction to the production, $\delta_P$.
In the multiplicative prediction, the decay corrections, which reduce
this rate, act also on $\delta_P$; in the additive prediction, they act
only on the LO production; and in the unexpanded prediction, $\delta_P$
is in addition enhanced by $1/(1+g)^2\simeq1.20$.

\begin{table}[t]
  \centering
  \begin{tabular}{@{}lrrrr@{}}
\toprule
\% of $\sigma_\Sigma$ & $N_b\geq0$ & $N_b=2$ & $N_b=1$ & $N_b=0$\\
\midrule
$\delta_D$ & $-0.34\,(1)$ & $-7.47\,(1)$ & $+16.19\,(4)$ & $+18.38\,(10)$\\
$\Delta_{PD}$ & $-0.21\,(4)$ & $-3.82\,(4)$ & $+8.16\,(16)$ & $+9.32\,(77)$\\
$\Delta_{\Gamma}$ & $-0.03$ & $-0.70$ & $+1.52$ & $+1.73\,(1)$\\
$\Delta_{DD}$ & $-0.03\,(2)$ & $+0.35\,(4)$ & $-1.96\,(12)$ & $+5.49\,(50)$\\
$\Delta_{\rm MC}$ & $+0.15\,(8)$ & $+0.16\,(8)$ & $+0.10\,(20)$ & $+0.28\,(44)$\\
\midrule
$\sigma_\Pi-\sigma_\Sigma$ & $-0.12\,(8)$ & $-4.01\,(10)$ & $+7.83\,(20)$ & $+16.81\,(95)$\\
\bottomrule
\end{tabular}

  \caption{Decay correction $\delta_D$ in the additive combination and
    the decomposition of the difference between the multiplicative and
    additive combinations, eq.~\eqref{eq:PimS}, in per cent of
    $\sigma_\Sigma$, at the central scales. $\Delta_{PD}$: products of the
    production and decay corrections; $\Delta_\Gamma$: normalisation of
    the decay corrections with the NLO width; $\Delta_{DD}$: products of
    the top and antitop decay corrections; $\Delta_{\rm MC}$: the
    remaining difference, which is due to the finite statistics of the
    two independent calculations and vanishes for infinite statistics.
    Statistical uncertainties on the last digits in parentheses;
    uncertainties below half a unit in the last digit are not shown.}
  \label{tab:decomposition}
\end{table}

Table~\ref{tab:decomposition} shows the decomposition of the difference
between the multiplicative and additive predictions into the three
classes of terms in eq.~\eqref{eq:PimS}. For $N_b=2$ and $N_b=1$, the
difference is dominated by the products of the production and decay
corrections, $\Delta_{PD}$, which are close to the value
$(\sigma_P/\sigma_{\LO}-1)\,\delta_D/(1+g)$ that they would have for an
NLO production correction proportional to the LO production cross
section, i.e., $-3.9\%$ for $N_b=2$, with a smaller contribution from the normalisation with the NLO
width. In other words, the multiplicative combination applies the
decay-induced migrations to the NLO production cross section, which is
$48\%$ larger than the LO one. For $N_b=0$, also the products of the two
decay corrections are important, $+5.5\%$: an event in which both $b$
jets are lost to radiation requires a correction in each decay. The
remaining difference $\Delta_{\rm MC}$, which is due to the finite
statistics of the two independent calculations, is $0.1$--$0.3\%$,
consistent with zero within two standard deviations.

\begin{table}[t]
  \centering
  \begin{tabular}{@{}lrrrr@{}}
\toprule
 & \multicolumn{4}{c}{additional jets}\\
\cmidrule(l){2-5}
$N_b=2$ [ab] & $0$ & $1$ & $2$ & $3$\\
\midrule
$\sigma_{\rm LO}$ & $121.10\,(4)$ & -- & -- & --\\
$\delta_P$ & $-14.44\,(9)$ & $72.41\,(5)$ & -- & --\\
$\delta_D$ & $-20.84\,(2)$ & $8.40$ & -- & --\\
$\sigma_\Sigma$ & $85.82\,(10)$ & $80.81\,(5)$ & -- & --\\
$\sigma_\Pi$ & $87.44\,(11)$ & $67.26\,(5)$ & $5.15\,(1)$ & $0.10$\\
\midrule
$\Delta_{PD}$ & $+2.33\,(7)$ & $-14.16\,(6)$ & $+5.48\,(1)$ & --\\
$\Delta_{\Gamma}$ & $-1.96$ & $+0.79$ & -- & --\\
$\Delta_{DD}$ & $+0.98\,(6)$ & $-0.17\,(2)$ & $-0.33$ & $+0.10$\\
$\Delta_{\rm MC}$ & $+0.27\,(13)$ & $-0.01\,(8)$ & -- & --\\
\midrule
$\sigma_\Pi-\sigma_\Sigma$ & $+1.62\,(15)$ & $-13.55\,(7)$ & $+5.15\,(1)$ & $+0.10$\\
\bottomrule
\end{tabular}

  \caption{Rates for $N_b=2$, in ab, as a function of the number of
    accepted jets in addition to the two $b$ jets, at the central
    scales: the contributions to the additive prediction,
    $\sigma_\Sigma=\sigma_{\LO}+\delta_P+\delta_D$, the multiplicative
    prediction, and the terms of their difference,
    eq.~\eqref{eq:PimS}, as in table~\ref{tab:decomposition}. A dash
    denotes a contribution that vanishes. Statistical uncertainties on
    the last digits in parentheses; uncertainties below half a unit in
    the last digit are not shown.}
  \label{tab:jets}
\end{table}

The products of the corrections in the multiplicative combination
include configurations with real emissions in both the production and
the decays, i.e., with up to three additional partons, whereas the
additive combination contains at most one. To identify where the
differences arise, table~\ref{tab:jets} repeats the decomposition for
$N_b=2$ as a function of the number of accepted jets in addition to the
two $b$ jets. Without additional jets, the two combinations almost
agree, $85.8\ab$ (additive) and $87.4\ab$ (multiplicative). The
difference arises with one additional jet. There, the additive
prediction consists of the real emission in the production with LO
decays, $\delta_P=72.4\ab$, and of the real emission in the decays,
$\delta_D=8.4\ab$, together $80.8\ab$, whereas the multiplicative
prediction is $17\%$ lower, $67.3\ab$. The difference is almost
entirely $\Delta_{PD}=-14.2\ab$. The decay corrections deplete the LO
rate without additional jets by $17\%$, and a similar depletion of the
$72.4\ab$ with a jet from the production accounts for most of
$\Delta_{PD}$, which also contains the terms in which the jet comes from
a decay and the production correction is virtual or unresolved.
A part of the depleted events reappears with two or three additional
jets, $5.3\ab$, which the additive combination does not contain. With
two additional jets, they come from an emission in the production
together with one in a decay, $\Delta_{PD}=+5.5\ab$, rather than from
emissions in both decays: $\Delta_{DD}=-0.3\ab$ is even negative, since
it also contains the depletion, by the corrections to the second decay,
of the events with a jet from the production and one from the first
decay. Three additional jets, $0.1\ab$, require an emission in each of
the three stages. The remaining depleted events migrate to the
categories with fewer $b$ jets. For $N_b=1$, the rates with no and with
one additional jet change by less than $2\%$, and the increase comes
entirely from events with two or three additional jets, $5.7\ab$, of
which $\Delta_{PD}$ contributes $5.6\ab$.

The differences in the $b$-jet categories are thus due to the decay
corrections, and the migrations that they induce, acting on events with
radiation in the production. For $N_b=2$, the net change of $-6.7\ab$
is the sum of the change of the rates with at most one additional jet,
$-11.9\ab$, and of the events in which the emissions in the production
and in the decays are both resolved as jets, $+5.3\ab$. The
size of the differences depends smoothly on the acceptance of the $b$
jets: if both $b$ jets are
required to have a transverse momentum above $16$, $32$ or $48\GeV$,
without a requirement on their rapidity, the multiplicative rate is
$3.0\%$, $5.0\%$ and $5.9\%$ below the additive one.

Configurations with radiation in both the production and the decays can
also be generated by parton showers, which act on the decay products of
all events, including those with radiation in the production. For the
$b$-jet categories, the difference between the additive and
multiplicative combinations is therefore similar in origin to the
difference between fixed-order and parton-shower-matched predictions,
and NLO+PS predictions with showered decays are expected to include a
part of it, with only the soft and collinear approximation for the
emissions beyond the first one. We have not tested this expectation
quantitatively.

\begin{figure}[t]
  \centering
  \includegraphics[width=\textwidth]{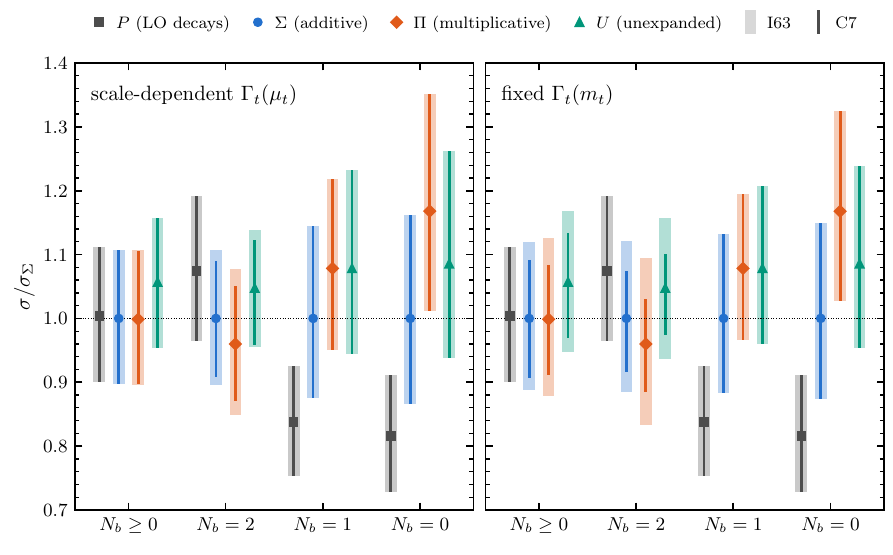}
  \caption{Fiducial rates of the four predictions, normalised to the
    central additive prediction, in the lepton-only selection and the
    three $b$-jet categories, with scale-dependent (left) and fixed (right)
    top-quark widths. The wide light bars show the I63 envelopes, the
    narrow dark bars the C7 envelopes. The statistical uncertainties of
    the central values are smaller than the markers.}
  \label{fig:rates}
\end{figure}

\subsection{Scale dependence and the top-quark width}
\label{sec:scaledep}

\begin{table}[t]
  \centering
  \begin{tabular}{@{}llcrrrr@{}}
\toprule
 & width & variation & $N_b\geq0$ & $N_b=2$ & $N_b=1$ & $N_b=0$\\
\midrule
$\sigma_P$ & -- & P7 & ${}^{+10.8}_{-10.3}$ & ${}^{+10.9}_{-10.3}$ & ${}^{+10.4}_{-10.1}$ & ${}^{+11.6}_{-10.8}$\\[2pt]
\midrule
$\sigma_\Sigma$ & $\Gamma_t(\mu_t)$ & C7 & ${}^{+10.7}_{-10.2}$ & ${}^{+9.0}_{-9.2}$ & ${}^{+14.5}_{-12.4}$ & ${}^{+16.1}_{-13.3}$\\[2pt]
$\sigma_\Sigma$ & $\Gamma_t(\mu_t)$ & I63 & ${}^{+10.8}_{-10.3}$ & ${}^{+10.8}_{-10.4}$ & ${}^{+14.5}_{-12.4}$ & ${}^{+16.1}_{-13.3}$\\[2pt]
$\sigma_\Sigma$ & $\Gamma_t(m_t)$ & C7 & ${}^{+9.2}_{-9.4}$ & ${}^{+7.4}_{-8.3}$ & ${}^{+13.2}_{-11.7}$ & ${}^{+14.9}_{-12.7}$\\[2pt]
$\sigma_\Sigma$ & $\Gamma_t(m_t)$ & I63 & ${}^{+12.0}_{-11.3}$ & ${}^{+12.1}_{-11.5}$ & ${}^{+13.2}_{-11.7}$ & ${}^{+14.9}_{-12.7}$\\[2pt]
\midrule
$\sigma_\Pi$ & $\Gamma_t(\mu_t)$ & C7 & ${}^{+10.7}_{-10.2}$ & ${}^{+9.5}_{-9.3}$ & ${}^{+13.0}_{-11.8}$ & ${}^{+15.7}_{-13.4}$\\[2pt]
$\sigma_\Pi$ & $\Gamma_t(\mu_t)$ & I63 & ${}^{+10.9}_{-10.3}$ & ${}^{+12.2}_{-11.6}$ & ${}^{+13.0}_{-11.8}$ & ${}^{+15.7}_{-13.4}$\\[2pt]
$\sigma_\Pi$ & $\Gamma_t(m_t)$ & C7 & ${}^{+8.5}_{-8.7}$ & ${}^{+7.3}_{-7.9}$ & ${}^{+10.8}_{-10.3}$ & ${}^{+13.4}_{-12.0}$\\[2pt]
$\sigma_\Pi$ & $\Gamma_t(m_t)$ & I63 & ${}^{+12.7}_{-12.1}$ & ${}^{+14.0}_{-13.3}$ & ${}^{+10.8}_{-10.3}$ & ${}^{+13.4}_{-12.0}$\\[2pt]
\midrule
$\sigma_U$ & $\Gamma_t(\mu_t)$ & C7 & ${}^{+9.5}_{-9.7}$ & ${}^{+7.3}_{-8.5}$ & ${}^{+14.3}_{-12.5}$ & ${}^{+16.3}_{-13.6}$\\[2pt]
$\sigma_U$ & $\Gamma_t(\mu_t)$ & I63 & ${}^{+9.5}_{-9.7}$ & ${}^{+8.7}_{-8.8}$ & ${}^{+14.3}_{-12.5}$ & ${}^{+16.3}_{-13.6}$\\[2pt]
$\sigma_U$ & $\Gamma_t(m_t)$ & C7 & ${}^{+7.3}_{-8.3}$ & ${}^{+5.1}_{-7.0}$ & ${}^{+12.0}_{-11.0}$ & ${}^{+14.1}_{-12.2}$\\[2pt]
$\sigma_U$ & $\Gamma_t(m_t)$ & I63 & ${}^{+10.5}_{-10.4}$ & ${}^{+10.5}_{-10.6}$ & ${}^{+12.0}_{-11.0}$ & ${}^{+14.1}_{-12.2}$\\[2pt]
\bottomrule
\end{tabular}

  \caption{Scale uncertainties, in per cent of the central value, for
    the four selections. C7: seven-point variation of the production
    scales with the decay scales correlated to $\mu_R$; I63:
    seven-point variation of the production scales and independent
    variation of the two decay scales; P7: production scales only.
    $\Gamma_t(\mu_t)$: scale-dependent NLO width at the decay
    renormalisation scale, eq.~\eqref{eq:runningwidth}; $\Gamma_t(m_t)$:
    fixed NLO width at $m_t$. The fixed-width unexpanded prediction
    with the C7 variation has the scale correlations of the published
    off-shell $\ttW$ calculations; the central decay scales are $m_t$
    in all cases.}
  \label{tab:bands}
\end{table}

\begin{figure}[t]
  \centering
  \includegraphics[width=\textwidth]{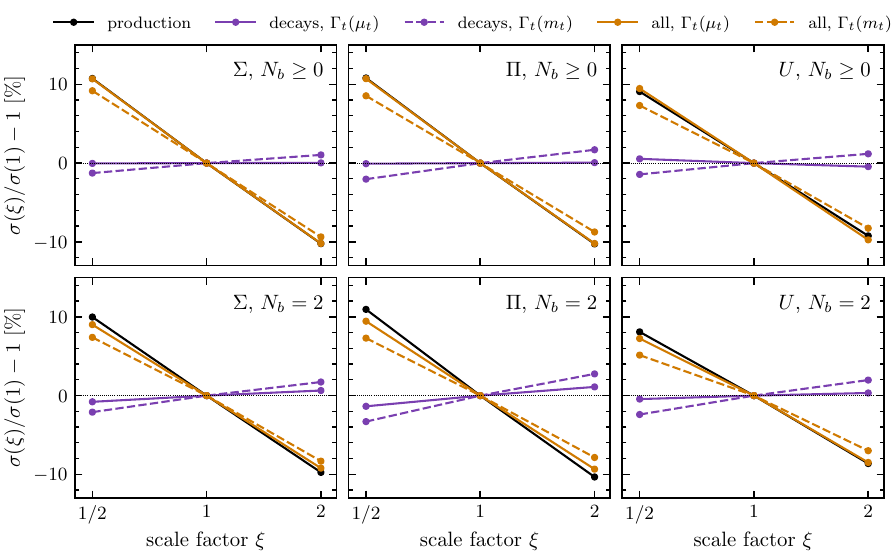}
  \caption{Relative change of the lepton-only (top) and two-$b$-jet
    (bottom) rates of the additive (left), multiplicative (middle) and
    unexpanded (right) predictions, as a function of a common factor
    $\xi$ for the production scales ($\xi_R=\xi_F=\xi$, decay scales at
    $m_t$), the decay scales ($\xi_t=\xi_{\bar t}=\xi$, production
    scales at $\mu_0$), and all four scales, with scale-dependent (solid) and
    fixed (dashed) top-quark widths.}
  \label{fig:response}
\end{figure}

The scale uncertainties of the rates are given in table~\ref{tab:bands}
and shown in figure~\ref{fig:rates}. The dependence on the individual
scales is illustrated in figure~\ref{fig:response}, which shows the
rates for the lepton-only selection and for $N_b=2$ as a function of a
common factor $\xi$ for the production scales only
($\xi_R=\xi_F=\xi$), the decay scales only ($\xi_t=\xi_{\bar t}=\xi$),
and all four scales together.

The production scales give an uncertainty of about $\pm10$--$11\%$ for
all selections, with the usual decrease of the rate with increasing scale.
With the scale-dependent width, the dependence of the additive and
multiplicative lepton-only rates on the decay scales is negligible,
$\pm0.1\%$ or less, as it vanishes exactly for an inclusive
observable. For $N_b=2$, it is $-0.8\%$ and
$+0.6\%$ ($-1.4\%$ and $+1.1\%$) for $\xi_t=\xi_{\bar t}=1/2$ and $2$ in
the additive (multiplicative) combination, and it reflects the
dependence of the migrations on $\as(\mu_t)$: a larger coupling leads to
more radiation in the decays and to fewer events with two $b$ jets. This
dependence is anti-correlated with the production-scale dependence. As a result, the
C7 variation, which correlates the decay scales with $\mu_R$, gives a
smaller uncertainty, ${}^{+9.0}_{-9.2}\%$ (${}^{+9.5}_{-9.3}\%$) for the
additive (multiplicative) combination, than the I63 variation,
${}^{+10.8}_{-10.4}\%$ (${}^{+12.2}_{-11.6}\%$). For $N_b=1$ and $N_b=0$,
which are increased by the decay corrections, the two dependences have
the same sign, and the C7 and I63 envelopes coincide.

With a fixed width, the spurious terms of
eqs.~\eqref{eq:Sfixed}--\eqref{eq:Pifixed} add a decay-scale dependence
of $-2.0\%$ and $+1.6\%$ ($-1.2\%$ and $+1.0\%$) to the lepton-only rate
in the multiplicative (additive) combination, also anti-correlated with
the production-scale dependence. This changes the uncertainty estimates
in opposite directions, depending on whether the scales are varied
together or independently. For the multiplicative combination and
$N_b=2$, the C7 uncertainty is reduced from ${}^{+9.5}_{-9.3}\%$ to
${}^{+7.3}_{-7.9}\%$, while the I63 uncertainty increases from
${}^{+12.2}_{-11.6}\%$ to ${}^{+14.0}_{-13.3}\%$. In the lepton-only
selection, for which the I63 and C7 envelopes with the scale-dependent
width are almost identical, ${}^{+10.9}_{-10.3}\%$ and
${}^{+10.7}_{-10.2}\%$, the fixed width gives ${}^{+12.7}_{-12.1}\%$ and
${}^{+8.5}_{-8.7}\%$. The reduction of the C7 uncertainty with fixed
widths is thus not related to an improved perturbative description, but
to a compensation between a physical and a spurious scale dependence.

\begin{figure}[t]
  \centering
  \includegraphics[width=\textwidth]{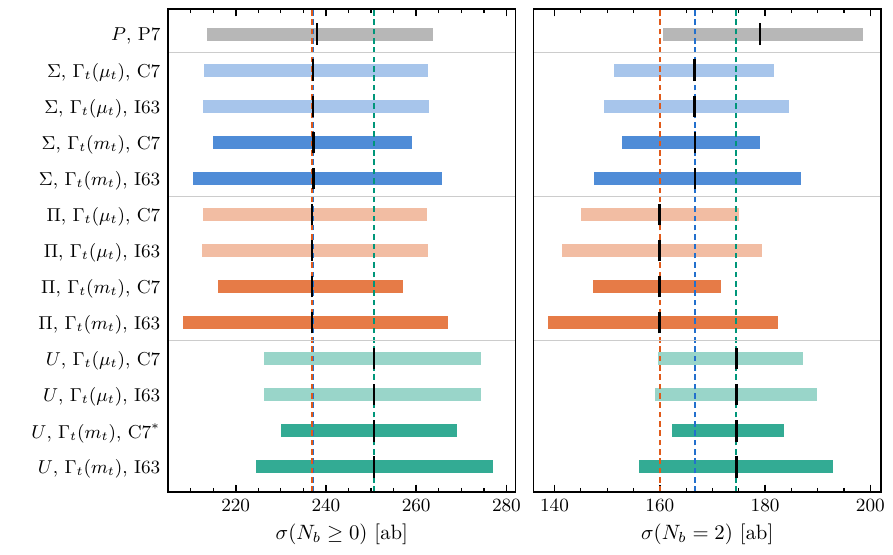}
  \caption{The lepton-only (left) and two-$b$-jet (right) rates with the
    scale uncertainties of all predictions and conventions. The bars
    show the envelopes, the vertical marks the central values; the
    dashed vertical lines indicate the central values of the additive
    (blue), multiplicative (orange) and unexpanded (green) predictions.
    The asterisk marks the unexpanded prediction with the fixed width
    and the scale correlations of the published off-shell $\ttW$
    calculations, but with central decay scales $m_t$.}
  \label{fig:bands}
\end{figure}

The unexpanded combination with a fixed width and the C7 variation
is the closest to the published off-shell $\ttW$
calculations~\cite{Bevilacqua:2020pzy,Denner:2020hgg,Bevilacqua:2020srb,Denner:2021hqi,Bevilacqua:2021tzp}.
It has the same correlations between the scale variations, although
the central scales differ, as discussed in section~\ref{sec:scales}. For
$N_b=2$, it gives the smallest uncertainty of all predictions,
${}^{+5.1}_{-7.0}\%$, see figure~\ref{fig:bands}. This agrees with the
uncertainties of ${}^{+5}_{-7}\%$ of both the off-shell and the
unexpanded NWA predictions in ref.~\cite{Bevilacqua:2020pzy} for
$\mu_0=m_t+m_W/2$, and the P7 uncertainty of our prediction with LO
decays, ${}^{+10.9}_{-10.3}\%$, agrees with the ${}^{+11}_{-10}\%$
found there with LO decays, even though the scale
choice, the parton densities and the fiducial selection are different.
Three effects reduce the uncertainty of the unexpanded combination
with respect to the one with LO decays: the dependence of the decay
corrections, which are proportional to the LO cross section, on the
production scales; the anti-correlated dependence on the decay scales
of the migrations; and the spurious dependence due to the fixed
width. With the scale-dependent width, the C7 uncertainty of the unexpanded
prediction is ${}^{+7.3}_{-8.5}\%$, and with independent variations of
the decay scales ${}^{+10.5}_{-10.6}\%$ (fixed) or ${}^{+8.7}_{-8.8}\%$
(scale-dependent).

For the unexpanded combination, a dependence on the decay scales
remains even with scale-dependent widths and in the absence of cuts.
Indeed, expanding eq.~\eqref{eq:Nincl} to relative order $\as^2$
gives terms proportional to $g^2\,\dsP^{(0)}$ and $g\,\dsP^{(1)}$,
both of which vary with the decay scales. This dependence is visible
in the upper right panel of figure~\ref{fig:response}, where the
lepton-only rate changes by about half a per cent when varying the
decay scales alone.

Most importantly, the differences between the central values of the
three NLO predictions are not covered by the conventional uncertainty
estimate. The fixed-width C7 band of the unexpanded prediction for
$N_b=2$, $[162.3,183.5]\ab$, does not contain the central value of the
multiplicative prediction, $160.0\ab$, while it contains the one of
the additive prediction, $166.6\ab$; see figure~\ref{fig:bands}, where the dashed lines
mark the central values. Conversely, the I63 band of the multiplicative
prediction with the scale-dependent width, $[141.5,179.4]\ab$, contains
the central values of both the additive and the unexpanded
predictions. We discuss the implications in
section~\ref{sec:discussion}.

\subsection{Differential distributions}
\label{sec:distributions}

\begin{figure}[t]
  \centering
  \includegraphics[width=\textwidth]{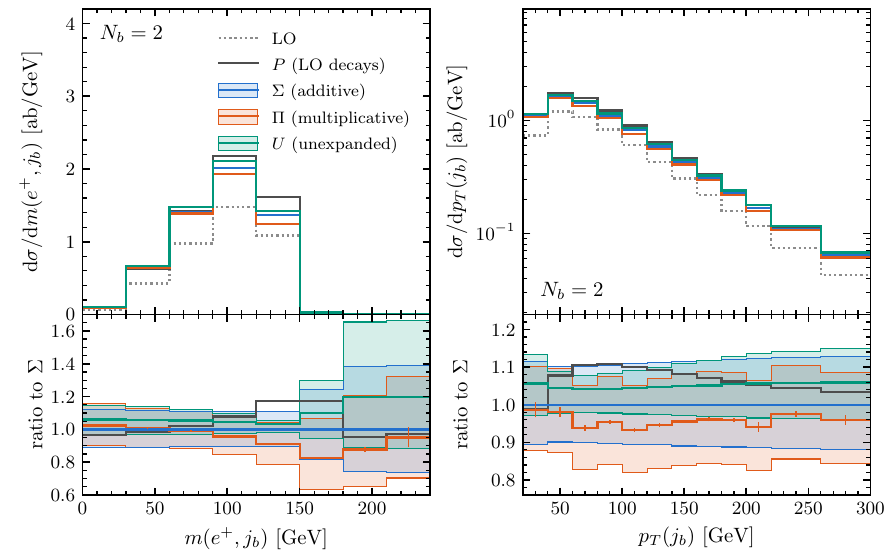}
  \caption{Invariant mass of the positron and the $b$ jet (left) and
    transverse momentum of the $b$ jet (right), for $N_b=2$. Upper
    panels: the LO prediction (dotted) and the central predictions with
    LO decays ($P$), additive ($\Sigma$), multiplicative ($\Pi$) and
    unexpanded ($U$). Lower panels:
    ratios to the additive prediction, with statistical uncertainties,
    and the scale-uncertainty bands, relative to the central additive
    prediction, of the additive and multiplicative predictions (I63,
    scale-dependent width) and of the unexpanded prediction (C7, fixed
    width). The first bin of $p_T(j_b)$ contains the
    acceptance threshold at $25\GeV$.}
  \label{fig:mlb}
\end{figure}

\begin{figure}[t]
  \centering
  \includegraphics[width=\textwidth]{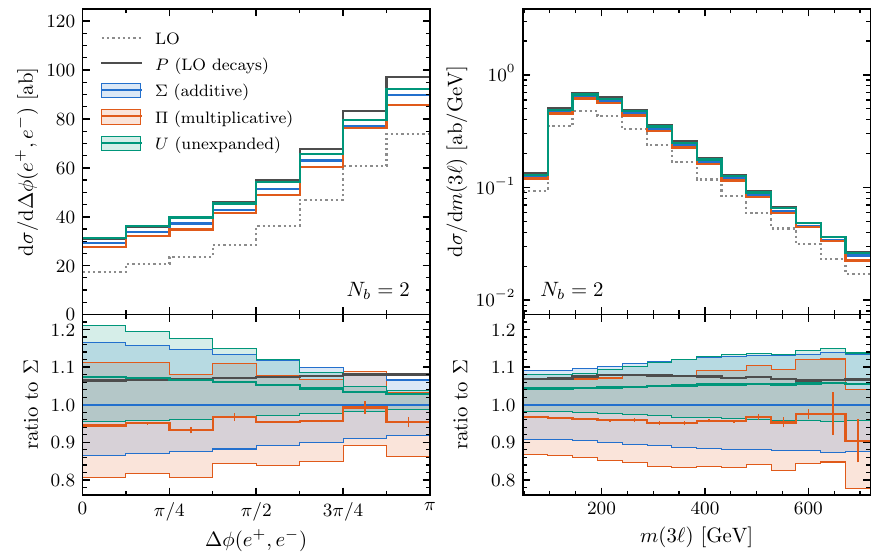}
  \caption{As figure~\ref{fig:mlb}, for the azimuthal angle between the
    positron and the electron from the two top-quark decays (left) and
    the invariant mass of the three charged leptons (right).}
  \label{fig:dphi}
\end{figure}

Differential distributions for $N_b=2$ are shown in
figures~\ref{fig:mlb} and~\ref{fig:dphi}. Of these, the invariant mass
of the positron and the $b$ jet from the same top-quark decay, $\mlb$,
in the left panel of figure~\ref{fig:mlb}, shows the largest
differences. At LO, this distribution has an endpoint at
$\sqrt{m_t^2-m_W^2}\simeq152.6\GeV$, and the radiation in the decays
shifts events from just below the endpoint to smaller masses. The
multiplicative combination amplifies this migration: it is lower than
the additive one by up to $9\%$ below the endpoint and by $17\%$ in the
bin that contains it, and slightly higher at small masses. The
unexpanded combination is a few per cent higher than the additive one
below the endpoint, and considerably higher above it, where the local
$K$ factor in eq.~\eqref{eq:NoverS} is large. Just below the endpoint,
the three predictions thus differ by about one and a half times the
width of the conventional fixed-width C7 band of the unexpanded
prediction, which does not contain the central value of the
multiplicative prediction, whereas the I63 band of the multiplicative
prediction, which is enhanced there by the decay-scale dependence,
contains the central values of the other two. Above the
endpoint, all predictions are effectively LO accurate, with large scale
uncertainties; this region is populated by real radiation that is
clustered with the $b$ quark, and it is also the region in which the
off-shell effects are large~\cite{Heinrich:2017bqp}. We note
that the pairing of the positron with the $b$ jet uses the parton-level
information on the parent top quark and on the flavour of the jet,
which is not available in a measurement; an observable with an
experimentally accessible pairing would be needed for a comparison with
data.

For the transverse momentum of the $b$ jet, in the right panel of
figure~\ref{fig:mlb}, radiation in the decays takes energy away from
the jet, so that the decay corrections reduce the distribution over
most of its range, by up to $10\%$ at intermediate transverse momenta.
Only the first bin, at the acceptance threshold, is hardly changed,
since it also receives $b$ jets that have lost energy to radiation. The
multiplicative combination enhances this pattern: it is within $2\%$ of
the additive one below $60\GeV$ and about $5\%$ below it at larger
transverse momenta, so that the two differ mildly in shape as well as
in normalisation; the same holds for the $\bar b$ jet. The unexpanded
prediction, in contrast, differs from the additive one by a nearly
constant factor of about $1.05$.

For the distributions that are only indirectly affected by the decay
corrections, such as the
invariant mass of the three leptons, in the right panel of
figure~\ref{fig:dphi}, and the transverse momentum of the antimuon from
the associated $W$ boson (not shown), the differences are mostly in the
normalisation of the two-$b$-jet category: the ratio of the
multiplicative to the additive prediction varies little, and the one of
the unexpanded prediction rises slowly towards large values, by about
$1\%$. The
conventional fixed-width C7 band of the unexpanded prediction is
particularly small at small invariant masses of the three leptons,
${}^{+3.6}_{-5.8}\%$ for $48<m(3\ell)<96\GeV$, and does not cover the
central value of the multiplicative prediction over most of the range of
this distribution.

The left panel of figure~\ref{fig:dphi} shows the azimuthal angle
between the positron and the electron from the two top-quark decays,
$\Delta\phi(e^+,e^-)$, which is sensitive to the spin correlations
between the top quarks~\cite{Bernreuther:2004jv,Behring:2019iiv}, and
thus to the contraction of the production and decay spin-density
matrices. The NLO corrections to the production change its shape
considerably: the ratio of the cross sections above and below
$\Delta\phi=\pi/2$ is $2.41$ at LO and $1.99$ with NLO production and
LO decays. With the decay corrections, it is $1.965\pm0.001$ in the
additive, $1.996\pm0.004$ in the multiplicative and $1.911\pm0.002$ in
the unexpanded combination. The multiplicative prediction is $5.0\%$
below the additive one for $\Delta\phi<\pi/2$ and $3.5\%$ for
$\Delta\phi>\pi/2$, and the unexpanded one $6.7\%$ and $3.7\%$ above
it, following the local $K$ factor through eq.~\eqref{eq:NoverS}. Also
for this spin-sensitive observable, the NLO predictions thus differ in
shape, by $1.6\%$ between the multiplicative and the additive and by
$4.5\%$ between the multiplicative and the unexpanded one, in addition
to their normalisation.

\section{Implications for fiducial \texorpdfstring{$\ttW$}{ttW} predictions}
\label{sec:discussion}

The most precise predictions for $\ttW$ production, at NNLO in QCD and
including the NLO electroweak
corrections~\cite{Buonocore:2023ljm,Becchetti:2026awn}, are available
for on-shell production, i.e., for observables that are inclusive in the
decays. Fiducial observables require the decays of the top quarks, for
which the NLO QCD corrections are known, both in the NWA and off
shell~\cite{Bevilacqua:2020pzy,Denner:2020hgg,Bevilacqua:2020srb,Denner:2021hqi,Bevilacqua:2021tzp}.
Our results concern these NLO predictions with decays: we discuss their
scale uncertainties in section~\ref{sec:underestimated}, compare them
with the NNLO corrections to the production in section~\ref{sec:nnlo},
and discuss in section~\ref{sec:onshell_offshell} how the NNLO
corrections to the production and to the decays can be combined with
each other and with the off-shell effects.

\subsection{Scale uncertainties of NLO predictions with decays}
\label{sec:underestimated}

The published NLO calculations of $\ttW$ with top-quark
decays~\cite{Bevilacqua:2020pzy,Denner:2020hgg,Bevilacqua:2020srb,Denner:2021hqi,Bevilacqua:2021tzp}
are performed with a fixed NLO width and a common renormalisation scale
for the production and the decays, which is varied together with the
factorisation scale. In the narrow-width limit, this corresponds to the
fixed-width unexpanded prediction with the C7 variation. Our results
show that the small scale uncertainty of these predictions,
${}^{+5}_{-7}\%$ compared to $\pm10$--$11\%$ for the production, is the
result of three compensating effects, one of which, the spurious
dependence on the decay scale due to the fixed width, is unphysical;
its size is consistent with the estimate of $1.5\%$ in
ref.~\cite{Bevilacqua:2020pzy}. With a scale-dependent width and an
independent variation of the production and decay scales, which is
natural since they are associated with different physical scales, the
uncertainty of the unexpanded prediction increases to about $\pm9\%$.

The compensation is not limited to the fixed width. Even with a
scale-dependent width, the physical migrations induced by the decay
corrections are anti-correlated with the production-scale dependence
for the most relevant selections, and a correlated variation of all
scales gives a smaller uncertainty than an independent one. A
compensation between two independent sources of higher-order
corrections, which happens to be present at NLO, need not persist at
the next order; this is the situation in which a correlated scale
variation is expected to underestimate the missing higher orders.

More importantly, the scale variation of any of the three predictions
does not probe the formally higher-order terms by which they differ.
The difference between the unexpanded and the additive predictions,
which corresponds to the spurious terms of ref.~\cite{Jezo:2023rht}, is
fixed by eq.~\eqref{eq:NoverS} and grows with the $K$ factor, which is
large for $\ttW$; the difference between the multiplicative and the
additive predictions is set by the products of the production and decay
corrections. For the fiducial rate with two $b$ jets, for example, the
three predictions span $9\%$, which is comparable to the full width of
the conventional uncertainty band, $12\%$, and the central value of the
multiplicative prediction lies outside of that band. The spread depends
on the central production scale through the $K$ factor, and is between
$6\%$ and $11\%$ for scales between $\mu_0/2$ and $2\mu_0$. Furthermore,
in an off-shell calculation the coupling in the decay matrix elements is
evaluated at the common scale rather than at $m_t$, which would move the
unexpanded prediction further away from the other two, by about $1\%$.

We therefore conclude that the conventional uncertainty estimate of the
NLO predictions for $\ttW$ with top-quark decays is too small, by a
factor that depends on the observable and on the central scale, and
that is about $1.5$ to $2$ for the two-$b$-jet rate. This factor compares the
conventional band with the spread and the bands of predictions that all
have NLO accuracy; that the bands cover the central values of the other
predictions does not imply that they cover the unknown higher-order
result. With the independent (I63) variation and a scale-dependent
width, the uncertainties of the additive and multiplicative
combinations, about $\pm11$--$12\%$ for this rate, are of the size of
the spread of the predictions. For fixed-order NLO predictions of
fiducial $\ttW$ observables with top-quark decays, we therefore suggest
using the additive or the multiplicative combination with
scale-dependent widths, with the I63 envelope as scale uncertainty and,
for observables that depend on the $b$ jets, with the difference between
the two combinations as an additional estimate of the effect of
radiation in both production and decays.

\subsection{Comparison with the NNLO corrections to the production}
\label{sec:nnlo}

The NNLO corrections to the on-shell production provide an independent
check of these uncertainty estimates. With the leading-colour two-loop
amplitudes, the NNLO QCD corrections increase the inclusive cross
section by about
$18\%$ at $\mu_0=m_t+m_W/2$~\cite{Buonocore:2023ljm,Becchetti:2026awn},
which places the NNLO
prediction above the upper edge of the scale uncertainty of the NLO
production cross section. For $\ttW$, even the
scale variation of the NLO production cross section thus does not cover
the first correction beyond it. This is an independent argument against
uncertainty estimates for the NLO predictions with NLO decays that are
substantially smaller than the uncertainty of the production, such as
the ${}^{+5\%}_{-7\%}$ of the conventional fixed-width correlated
variation. With independent variations of the production and decay
scales and scale-dependent widths, the uncertainties of the additive and
multiplicative predictions are similar to or larger than the uncertainty
of the production.

The NNLO corrections are not included in any of the predictions
considered here, and their size after the fiducial cuts and with the
dynamical scale of eq.~\eqref{eq:scale} is unknown. If the inclusive
correction applied to the fiducial rates as a normalisation, the NNLO-corrected two-$b$-jet rate would lie above the
upper edges of the uncertainty bands of the additive and multiplicative
predictions in figure~\ref{fig:bands}. The unexpanded prediction is
closer to it than the others, but this is due to the spurious enhancement of
its NLO production correction in eq.~\eqref{eq:Nincl}, which mimics a
part of the NNLO correction to the production.

\subsection{Towards fiducial predictions beyond NLO}
\label{sec:onshell_offshell}

A fiducial prediction beyond NLO has to combine the NNLO corrections to
the production with those to the decays, which are known
differentially~\cite{Gao:2012ja,Brucherseifer:2013iv}. The established
way to do this is the strict expansion, i.e., the additive combination
at NNLO, as in the NNLO calculations of top-pair and single-top
production and
decay~\cite{Gao:2017goi,Behring:2019iiv,Czakon:2020qbd,Berger:2016oht,Campbell:2020fhf},
in which the products of the NLO corrections to the production and to
the decays are part of the NNLO terms. The multiplicative combination
is an alternative that keeps the factorised structure of the NWA:
replacing the NLO production cross section and the NLO decay densities
in eq.~\eqref{eq:Pi} by their NNLO counterparts applies the decay
corrections, and the migrations that they induce, to the full NNLO
production cross section. Both preserve the inclusive normalisation,
and they differ by products of the corrections beyond NNLO. Such
products describe a physical effect: the corrections to the decay of a top quark with a
given momentum and spin apply equally to the top quarks from the LO
production and to those from the corrections to the production. At NLO,
where the NNLO corrections are missing from both combinations, it cannot
be decided whether the multiplicative one is closer to the full result
than the additive one; in $t$-channel single-top production, for
example, the NNLO corrections to the decays largely cancel against the
products of the production and decay
corrections~\cite{Berger:2016oht,Campbell:2020fhf}. For the $b$-jet
observables, the difference between the two is rather a measure of the
multiple-emission effects, which have to be included in the uncertainty
of fixed-order predictions, or described by matching to parton showers.

A full off-shell NLO calculation includes, compared to the NWA, the
finite-width effects, the non-resonant and singly-resonant
contributions with their interferences, and the non-factorisable
corrections. For sufficiently inclusive observables, these are
formally suppressed by $\Gt/m_t\simeq0.8\%$. For the integrated
fiducial $\ttWp$ cross section with two $b$ jets, they are below
$0.2\%$ for a selection similar to ours, for both scale choices of
ref.~\cite{Bevilacqua:2020pzy}; we have not computed them for our
selection, and assume in the following that they are of the same size.
In specific regions, however, they
are large: in the tails of transverse-momentum and $H_T$ distributions,
where the singly-resonant contributions are enhanced, the NWA
predictions for $\ttW$ differ from the off-shell ones by several tens of
per cent~\cite{Bevilacqua:2020pzy,Denner:2020hgg,Bevilacqua:2021tzp},
and in top-pair production the NWA does not describe the lepton--$b$-jet
invariant mass around and above its kinematic
edge~\cite{Heinrich:2017bqp}.
In these regions, an off-shell calculation is indispensable.

For the two-$b$-jet rate and for the bulk of its distributions, on
the other hand, off-shell effects of this size are much smaller than the
formally higher-order differences between the NLO predictions found
here, and than the NNLO corrections to the production. The precision of
the predictions for these observables is therefore limited by the
perturbative corrections to the production and to the decays, and by
their combination, not by the off-shell effects. In the NWA, these can
be improved systematically: the inclusive normalisation is preserved
exactly, in the additive and in the multiplicative combination; the
production and decay scales can be chosen and varied independently,
according to their physical scales; and the NNLO corrections to the
production and to the decays can be included as described above. In an off-shell
calculation, the width enters the propagators, so that its narrow-width
limit is the unexpanded combination, which does not preserve the
inclusive normalisation, eq.~\eqref{eq:Nincl}, unless this is corrected
for, by a matching to the on-shell cross section as in the NLO+
prediction of ref.~\cite{Denner:2012yc} or by the inverse-width
expansion of ref.~\cite{Jezo:2023rht}; and the NNLO corrections to the
production can only be included approximately, for example through a
$K$ factor.

The two approaches are thus complementary. Provided that the off-shell
effects are as small for our selection as found in
ref.~\cite{Bevilacqua:2020pzy} for a similar one, the most precise
predictions for the two-$b$-jet rate and for the bulk of its
distributions can be obtained in the NWA, with the NNLO corrections to the production
and to the decays, and with the off-shell effects added as the difference between the off-shell and the unexpanded NWA
predictions at NLO with the same setup; we leave such a combination to
future work. In the regions dominated by finite-width and
singly-resonant effects, the off-shell calculation is required. Since
the measured
cross sections are $13$--$22\%$ above the NNLO
predictions~\cite{CMS:2022tkv,ATLAS:2024moy,CMS:2025iwa}, a consistent
combination of the NNLO production with the decays, together with an
uncertainty estimate that does not underestimate the effects of the
decays, will be important for the interpretation of the measurements
in fiducial regions.

\section{Conclusions}
\label{sec:conclusions}

We have studied the combination of the NLO QCD corrections to the
production and to the decays of the top quarks in trilepton $\ttWp$
production in the narrow-width approximation, with spin correlations
and with independent renormalisation scales for the production and the
two decays. In the additive combination, the corrections are combined
strictly at NLO, including the expansion of the top-quark width; in the
multiplicative combination, the NLO production cross section is
multiplied by the NLO decay densities, each normalised with the NLO
width, and the products of the corrections are computed with
spin-density matrices for all combinations of virtual and real
corrections. Both combinations preserve the inclusive
normalisation, provided that the NLO width is evaluated at the decay
renormalisation scale. We have also obtained the prediction with LO
decays and the unexpanded prediction, which is the narrow-width limit of
a full off-shell NLO calculation with a fixed width.

For observables that are fully inclusive in the decay products, the
additive and multiplicative combinations are exactly identical, bin by
bin. They differ for observables that depend on the $b$ jets: the decay
corrections induce sizeable migrations between the categories with
different numbers of $b$ jets, which the multiplicative combination
applies to the NLO rather than the LO production cross section. The
resulting differences range from a few per cent to almost $20\%$. They
are dominated by the products of the production and decay corrections,
and they are concentrated in events with additional jets: the decay
corrections, and the migrations that they induce, also act on events
with radiation in the production, as they do in parton showers.
Distributions that are only indirectly affected by the decays mostly
change in normalisation. The unexpanded prediction does not preserve
the inclusive normalisation, and lies several per cent above the
additive one in all selections; it exceeds the multiplicative
prediction for two $b$ jets, agrees with it for one and falls below it
for none.

With a fixed width, a spurious dependence on the decay scales arises,
which is anti-correlated with the production-scale dependence. Together
with the physical, also anti-correlated, dependence of the decay-induced
migrations, it can reduce the uncertainty obtained with a correlated
variation of all scales by up to a factor of two, compared to
independent variations of the production and decay scales with
scale-dependent widths. Such a reduced uncertainty does not cover the
differences between the central values of the NLO predictions, and it is
also hard to reconcile with the NNLO corrections to the production,
which exceed even the scale uncertainty of the NLO production cross
section. We conclude that the conventional uncertainty estimates of NLO
predictions for $\ttW$ with top-quark decays are too small. For the
two-$b$-jet rate and the bulk of its distributions, the formally
higher-order differences between the NLO predictions, and the NNLO
corrections to the production, are much larger than the off-shell
effects found in the literature for a similar selection. If these are
equally small for our selection, the precision of these predictions
is limited by the perturbative corrections to the
production and to the decays, and by their combination, while the
off-shell calculation remains indispensable in the regions in which the
finite-width effects are large.

Our study is restricted to one charge of the $W$ boson, one assignment
of the lepton flavours, on-shell $W$ bosons and a theoretical fiducial
selection at fixed order, and it does not include the NLO electroweak
corrections and the subleading electroweak production channels, parton
showers or the uncertainties due to the parton densities. Since parton
showers generate multiple emissions in production and decays, we expect
them to account for a part of the differences between the additive and
multiplicative combinations for the $b$-jet observables; we have not
quantified this. Matching the multiplicative combination with NLO
decays to parton showers is a natural next step. The conclusions about the scale
dependence of the top-quark width, on the other hand, apply to any
calculation with top-quark decays at NLO, also for other processes,
such as top-pair production in association with a $Z$ or Higgs boson,
or four-top-quark production. Beyond NLO, the corrections to the
production and to the decays are traditionally combined in a strict
expansion, i.e., additively. The multiplicative combination is an
alternative that keeps the factorised structure of the NWA and retains
the products of the corrections, and the difference between the two can
again serve as an estimate of the uncertainty of the combination. Adding
the off-shell effects at NLO to such predictions would give the most
precise predictions for the fiducial $\ttW$ cross sections.

\section*{Code availability}

The code used for this work is available at
\url{https://github.com/rikkert-frederix/mg5amcnlo/tree/fnlo-multiplicative-nlo-decays}.

\acknowledgments

We have used the generative AI tools Claude (Anthropic) and Codex
(OpenAI) as an aid in developing the code and preparing the manuscript.

\appendix

\section{Reconstruction of the derived predictions and of the decomposition}
\label{app:reconstruction}

The integrations of section~\ref{sec:setup} give four predictions at all
81 scale points: the additive and the multiplicative combination, each
with a scale-dependent and with a fixed width. From the two additive
predictions, we reconstruct the LO prediction, the prediction with LO
decays and the decay corrections, and from these the unexpanded
prediction. From the multiplicative prediction with the scale-dependent
width, we reconstruct the terms of eq.~\eqref{eq:PimS}, into which the
difference between the multiplicative and additive predictions
decomposes.

At fixed production scales, the dependence of the predictions on the
decay scales is known exactly, through eqs.~\eqref{eq:decayscale}
and~\eqref{eq:runningwidth}. With $r_i=r(\mu_i)$ and the scale-dependent
width, the additive prediction is linear in $r_t$ and $r_{\bar t}$,
\begin{equation}
  \dd\sigma_\Sigma=\dd\sigma_P+\dd\delta_{D,t}\,r_t+\dd\delta_{D,\bar t}\,r_{\bar t}\,,
  \label{eq:Sfit}
\end{equation}
where $\dd\delta_{D,i}$ are the decay corrections of the top and antitop
quark at $\mu_i=m_t$, with
$\dd\delta_D=\dd\delta_{D,t}+\dd\delta_{D,\bar t}$, and $\dd\sigma_P$ is
independent of the decay scales. The fixed-width prediction differs by
the term in eq.~\eqref{eq:Sfixed}, which is proportional to the LO
prediction. At each of the nine production-scale points and in every
bin, we obtain $\dd\sigma_P$, $\dd\delta_{D,t}$ and
$\dd\delta_{D,\bar t}$ from a fit of eq.~\eqref{eq:Sfit} to the nine
decay-scale points of the prediction with the scale-dependent width, and
$\dd\sigma_{\LO}$ from the slope of the difference between the
predictions with fixed and scale-dependent widths in $g\,(r_t+r_{\bar t}-2)$,
eq.~\eqref{eq:Sfixed}. In the latter fit we allow for a constant.
Eq.~\eqref{eq:Sfixed} holds event by event, but the integrations with
fixed and scale-dependent widths do not always contain the same events,
and the difference of their central values would otherwise enter $\dd\sigma_{\LO}$ amplified by
$1/g$. The unexpanded prediction then follows as
\begin{equation}
  \dd\sigma_U=\frac{\dd\sigma_\Sigma^{\rm fixed}+2g\,\dd\sigma_{\LO}}{(1+g)^2}
  \label{eq:Nrec}
\end{equation}
with a fixed width, and with $(1+g)^2$ replaced by
$(1+g\,r_t)(1+g\,r_{\bar t})$ with a scale-dependent width. For the
multiplicative prediction with the scale-dependent width, the product
\begin{equation}
  \dd\sigma_\Pi\,(1+g\,r_t)(1+g\,r_{\bar t})
  =A_0+A_t\,r_t+A_{\bar t}\,r_{\bar t}+A_{t\bar t}\,r_tr_{\bar t}
  \label{eq:Pifit}
\end{equation}
is bilinear in $r_t$ and $r_{\bar t}$, with
$A_0=(\dsP^{(0)}+\dsP^{(1)})\otimes\D{0}{t}\otimes\D{0}{\bar t}$,
$A_t=(\dsP^{(0)}+\dsP^{(1)})\otimes\dd\Gamma_t^{(1)}\otimes\dd\Gamma_{\bar
t}^{(0)}/(\Gamma_t^{(0)}\Gamma_{\bar t}^{(0)})$, and similarly for
$A_{\bar t}$ and $A_{t\bar t}$. The four coefficients are obtained from a
fit to the nine decay-scale points. The terms in eq.~\eqref{eq:PimS}
are then
\begin{equation}
  \Delta_{PD}=\frac{A_t+A_{\bar t}-2g\,\sigma_P-\delta_D}{1+g}\,,\qquad
  \Delta_{DD}=\frac{A_{t\bar t}-g\,(A_t+A_{\bar t})+g^2A_0}{(1+g)^2}\,,
  \label{eq:terms}
\end{equation}
and $\Delta_\Gamma=-g\,\delta_D/(1+g)$. Since $A_0$ and $\sigma_P$ are
determined from different integrations, the sum of these three terms
differs from $\sigma_\Pi-\sigma_\Sigma$ by the statistical term
$\Delta_{\rm MC}=(1-g)\,(A_0-\sigma_P)/(1+g)$, which we include in
tables~\ref{tab:decomposition} and~\ref{tab:jets}.

The fits of eqs.~\eqref{eq:Sfit} and~\eqref{eq:Pifit} describe the
decay-scale dependence of the rates of every integration with a relative
accuracy of $10^{-7}$, the precision with which the weights are stored,
which confirms eq.~\eqref{eq:decayscale} and the implementation of the
scale dependence of the widths. For the pairs of integrations with
identical events, eqs.~\eqref{eq:Sfixed} and~\eqref{eq:Pifixed} hold to
the same accuracy. For the lepton-only selection, the reconstructed
quantities can be compared with the contributions to the additive rate
that the integrator records separately. The Born contribution is
$161.40\pm0.06\ab$, as the reconstructed $\sigma_{\LO}$; its sum with
the NLO correction to the production is $237.99\pm0.12\ab$, as
$\sigma_P$; and the corrections to the two decays and the width
counterterms add up to $-0.81\pm0.01\ab$, as $\delta_D$. The coefficient
$A_0$ of the multiplicative prediction, which is a determination of
$\sigma_P$ with the multiplicative part of the implementation, agrees
with $\sigma_P$ of the additive one within $(0.12\pm0.07)\%$ for the
lepton-only selection, and within $(0.12\pm0.06)\%$,
$(0.10\pm0.20)\%$ and $(0.29\pm0.45)\%$ for $N_b=2$, $1$ and $0$. The
statistical uncertainties of all reconstructed quantities are obtained
in the same way as for the other predictions, from the scatter of the
ten integrations, see section~\ref{sec:setup}.

\section{Further checks of the implementation}
\label{app:validation}

\paragraph{Inclusive identity.} The additive and multiplicative
combinations, each with scale-dependent and with fixed widths, have been
integrated once without any cuts, with the setup of
section~\ref{sec:setup}. Averaging the two widths, which have the same
central prediction, the total rates are $\sigma_\Sigma=521.6\pm0.5\ab$ and
$\sigma_\Pi=520.9\pm0.5\ab$, i.e.,
$\sigma_\Pi/\sigma_\Sigma-1=(-0.13\pm0.15)\%$. Applying the
reconstruction of appendix~\ref{app:reconstruction} to the two
additive integrations without cuts gives the inclusive production
$K$ factor quoted in section~\ref{sec:predictions}.
We have also compared sixteen
distributions that depend only on the momenta of the top quarks and of
the associated $W$ boson: the transverse momenta, rapidities, invariant
masses and angular separations of $t$, $\bar t$, $W^+$, $t\bar t$ and
$t\bar tW^+$. With the uncertainties estimated by the integrator, which
are a few per cent per bin, the differences between the two
combinations are consistent with statistical fluctuations.

\paragraph{Decay scales and widths.} In the same integrations, the
total rate with the scale-dependent width changes by at most $7\cdot10^{-6}$ in
the additive and by $1.2\cdot10^{-4}$ in the multiplicative combination
when the two decay scales are varied by factors of two. This verifies
$\int\D{1}{i}=0$, i.e., that the subtracted real and virtual corrections
to each decay integrate to the NLO width that normalises them. With the
fixed width, the multiplicative rate changes by factors of $0.98033$ and
$1.01635$ for $\xi_t=\xi_{\bar t}=1/2$ and $2$, compared to $0.98034$
and $1.01634$ from eq.~\eqref{eq:Pifixed}.

\paragraph{Infrared cancellations and one-loop amplitudes.} At the
start of every integration, the cancellation of the infrared poles
between the virtual corrections and the integrated subtraction terms is
verified at $60$ phase-space points for each of the two orderings of
the incoming partons, with a relative tolerance of $10^{-5}$, and the soft and collinear limits of
the real-emission matrix elements are compared with the subtraction
terms for all eight FKS configurations, six in the production and one
in each decay. The analytic expression that we use for the one-loop
corrections to the top-quark decay, based on
ref.~\cite{Campbell:2004ch}, has been compared with MadLoop at
$2.5\cdot10^5$ phase-space points, with a largest relative difference
of $9\cdot10^{-11}$.

\bibliographystyle{JHEP}
\bibliography{references}

\end{document}